\documentclass[journal]{vgtc}                     

\onlineid{0}

\vgtccategory{Research}

\title{RealityGraph: Semantic Scene Graphs with Rich Object Relationships in Augmented Reality}

\author{%
  \authororcid{Michael Pabst}{0000-0002-7985-4652},
  \authororcid{Jan Kolberg}{0009-0006-8106-4429},
  \authororcid{Verena Biener}{0000-0002-2856-5076},
  \authororcid{Thinesh Thiyakesan Ponbagavathi}{0009-0009-3920-1233}, \\
  \authororcid{Shohei Mori}{0000-0003-0540-7312},
  \authororcid{Alina Roitberg}{0000-0003-4724-9164}, and
  \authororcid{Dieter Schmalstieg}{0000-0003-2813-2235}
}

\authorfooter{
  \item
  	Michael Pabst, Jan Kolberg, Verena Biener, Shohei Mori, and Dieter Schmalstieg are with the Visualization Research Center, University of Stuttgart, Germany. E-Mail {\{first.last\}@visus.uni-stuttgart.de}. 
  \item
  	Michael Pabst is with the International Max Planck Research School for Intelligent Systems (IMPRS-IS).

  \item Dieter Schmalstieg is with Graz University of Technology, Austria.

  \item Thinesh Thiyakesan Ponbagavathi and Alina Roitberg are with the University of Hildesheim, Germany.
}

\abstract{%
Augmented reality (AR) requires advanced scene understanding to enable context-awareness and spatially grounded interaction. Scene understanding based on machine learning has made tremendous progress, but its application in AR has been restricted mainly to interaction with individual objects. Multi-object relationships, which are essential for complex tasks and high-level reasoning, have been largely neglected. In this paper, we present \rg, a novel framework that relies on a Semantic Scene Graph (SSG) for context-aware interactions in AR. We leverage foundation models to generate an SSG from real-world observations and ensure that the SSG is rich in representing both objects and their relationships. We evaluate the SSG on various benchmarks, including 3D object segmentation and complex query understanding. \rg~outperforms previous approaches, demonstrating its effectiveness in semantic understanding and object retrieval. We demonstrate the versatility of the SSG and, in particular, the stored relationships, for spontaneously performing tasks such as object search, inventorizing, spatial navigation, or remote control. We present results from two exploratory user studies: the first provides qualitative insights into the benefits of an SSG in AR applications, while the second provides quantitative evidence that an SSG offers advantages over a node-only baseline. In addition, we present a situated authoring tool that lets the user inspect and improve the SSG directly in AR. We conducted a quantitative evaluation of our AR authoring tool using a custom dataset, showing that AR-based authoring improves the quality of the SSG.
}

\keywords{augmented reality, situated intelligence, spatial intelligence, 3D scene understanding, semantic scene graphs}

\teaser{
  \centering
  \includegraphics[width=\linewidth]{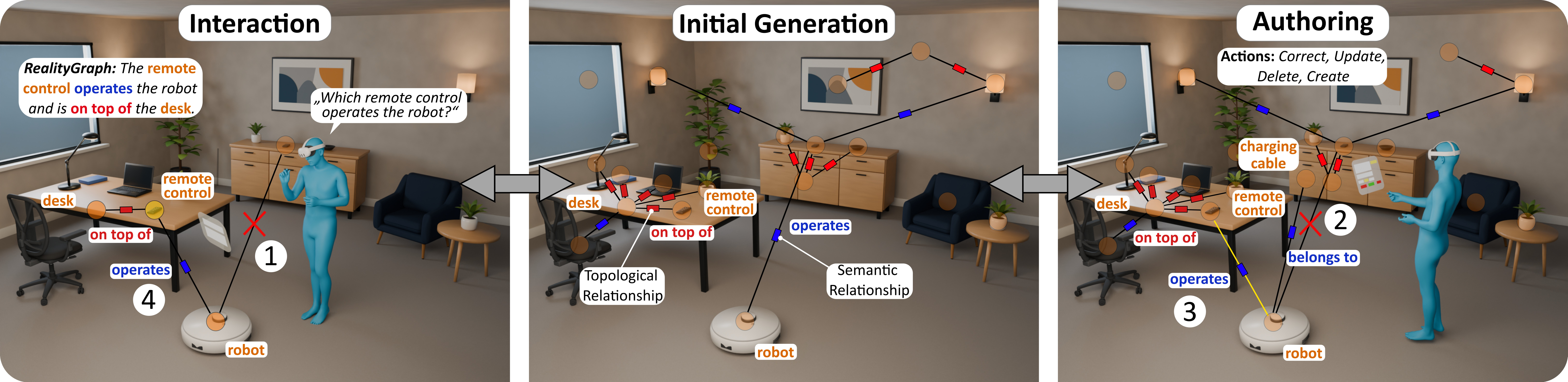}
  \caption{%
    We illustrate the lifecycle of a semantic scene graph (SSG) using images from a simulated environment for improved clarity. Note that our framework operates in the physical world. (left) During initial generation, an SSG is constructed from 3D scans.
      (middle) A human user (cyan) refines the initial SSG by adding, e.g., a relationship with hidden objects like the charging cable. (right) The human user interacts with the SSG via a user interface agent. The agent searches the SSG to help the user, for example, by highlighting a relevant object in the scene.
      If the human user detects errors (1) in the semantic structure, the SSG can be fixed on the spot. The user can update, delete, or add nodes and edges as needed. A wrongly assigned edge is deleted (2), whereas the selected edge (yellow) represents a newly created relationship between the remote control and the robot (3). This human-in-the-loop authoring process improves the SSG for subsequent interactions (4). 
  }
  \label{fig:teaser}
}

\graphicspath{{figs/}{figures/}{pictures/}{images/}{./}} 

\usepackage{booktabs}                  
\usepackage{lipsum}                    
\usepackage{mwe}                       
\usepackage{ccicons}                   

\usepackage{mathptmx}                  

\newcommand{\rg}{RealityGraph}
\newcommand{\para}[1]{\emph{#1}}
\usepackage{multirow}
\usepackage{tabularx}
\usepackage{makecell}
\usepackage{bm}

\begin{document}


\firstsection{Introduction}

\maketitle

As already noted in the seminal paper of Milgram et al.~\cite{Milgram1995}, acquiring a sufficient  \textit{extent of world knowledge} to enable context-aware interfaces is a fundamental problem in augmented reality (AR). The world knowledge is not limited to geometry and appearance, which are already addressed well by traditional 3D reconstruction techniques. Context-awareness also requires \textit{scene understanding}, i.e., a semantic description of objects and their relationships. 

Scene understanding has made great progress through the application of large language models (LLM). A multimodal large language model (MLLM) uses a vision encoder to generate textual descriptions of visual content and answer questions about images.

The combination of the 3D scanning capabilities of AR devices with the scene understanding of MLLM makes it possible to address new application areas in AR, such as automatic content generation~\cite{chen2025llmer, santarnecchi2025minevra}, physical interaction with objects \cite{dogan2024augmented, xu2024multimodal} and instructional guidance \cite{srinidhi2024xair}. However, existing research on applying MLLM to AR focuses only on \textit{object detection}, i.e., generating a list of physical objects with annotations. In contrast, the \textit{semantic relationships between objects}, although crucial for high-level reasoning, are less explored. 

We address this shortcoming by adopting a \textit{semantic scene graph} (SSG)~\cite{Kim2020} to represent the real world in AR. SSG technology has seen a recent surge in popularity, especially in robotics, because of its ability to \textit{represent both objects and relationships as first-class citizens}. Such a capability enables logical reasoning about human activities in a physical environment, unlocking dramatic improvements in the scope of tasks that can be addressed by AR.

Clearly, the availability of SSG technology presents an opportunity for AR interfaces that are significantly more responsive and adaptive to the real world. However, SSG technology has mostly been assessed with non-interactive testing or with robots instead of humans. In AR, to date, only simpler object-centric semantic scene representations have been considered. 

In this paper, we investigate whether a fully featured SSG containing both objects and relationships can enhance AR interfaces for human-centric tasks. We specifically focus on the advantage semantic relationships provide over pure object-centric systems.
As our primary contribution, we investigate the research question whether \emph{object relationships improve AR interfaces for human-centric tasks compared to node-only systems, either for the LLM through the availability of such relationships or to the human user through their visualization}.
In other words, we examine how different scene representations affect the effectiveness of AR interfaces. For that purpose, we have developed \rg~(\figurename~\ref{fig:teaser}), an AR framework that leverages an SSG with rich semantic relationships for advanced guidance and assistance. As the main use cases of \rg, we introduce situated visualization~\cite{Thomas2018}, object grounding, and visual question answering. We show that our semantic scene graph outperforms na\"ive MLLM approaches in terms of retrieval performance on complex queries in 3D scenes. In addition, the results demonstrate that the presence and visualization of objects relationships in the SSG enables faster and more accurate task performance than an object-centric baseline without relationships and is also preferred by users.

As a secondary contribution, we investigate the research question whether \emph{situated authoring in AR can improve the quality of the SSG}.
We were interested in whether humans and SSG can act synergistically by letting humans annotate and correct the SSG at runtime. Since automatic scanning procedures rarely deliver perfect semantic data, letting the human user volunteer improvements is a novel opportunity not considered in typical use cases from machine learning or robotics. 
To address this question, we develop a situated editing tool for SSG, let humans use it and evaluate the quality of the resulting enhanced SSG compared to the unmodified SSG.
Our results provide evidence that situated authoring through humans improves the SSG.

We illustrate our work through a series of technical evaluations assessing the effectiveness of the SSG in answering semantic queries and the improvement of SSG quality through authoring, complemented by a two-part exploratory user study.

\section{Related work}

\subsection{Interacting with physical objects in AR}

Interaction in AR has traditionally involved physical objects enriched by digital information. However, until recently, the semantics of the scene (which objects exist and what can be done with them?) were assumed static and provided to the AR application ahead of time. Many previous AR applications literally hardcoded object semantics by attaching fiducial markers or barcodes to physical objects. With the increasing availability of MLLM tools, AR gradually acquires the ability to respond to novel environments.

Recent progress in MLLM, such as GPT-5 \cite{singh2025openai}, LLAMA \cite{touvron2023llama}, Gemini \cite{reid2024gemini}, and Ferret \cite{zhang2024ferret} has greatly improved visual-spatial intelligence \cite{yang2025thinking}. An LLM possesses advanced linguistic intelligence, while an MLLM goes beyond pure language by incorporating computer vision and other modalities to obtain a more human-like understanding of images and scenes. These new technologies raise the potential to provide more responsive and meaningful AR experiences to users \cite{bozkir2024embedding, srinidhi2024xair, tang2025llm}. Recent work has integrated MLLM into AR to enable interactions with physical objects~\cite{dogan2024augmented, srinidhi2024xair}. Given the computational demands of AI-enhanced AR, several approaches adopt client-server architectures to offload intensive AI processing and semantic mapping~\cite{tekaev2026microservice, singh2026semanticxr, srinidhi2024xair}. Focusing on object-level interactions, XR-Objects \cite{dogan2024augmented} explores the concept of augmented object intelligence, enhancing physical objects with digital interaction capabilities through an MLLM. Other work \cite{srinidhi2024xair, zhao2025guided} integrates MLLM into AR systems to provide assistance for interacting with physical objects during real-world tasks. However, the limitation of using on-the-fly semantic segmentation and classification is the lack of a persistent semantic model that transcends individual objects~\cite{xu2024multimodal}. Our work differs in its use of an SSG as a 3D scene representation to interact with physical objects.

\begin{figure*}
    \centering
    \includegraphics[width=\linewidth]{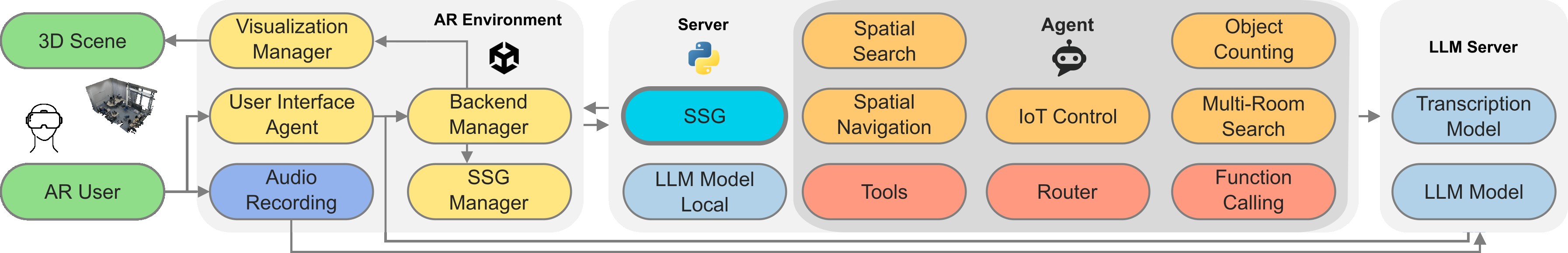}
    \caption{The software architecture of \rg ~is arranged into a client and a server part. The client executes on a mobile AR device, such as a Meta Quest 3 headset. The server executes on a stationary computer and includes an LLM server component, which can either run as part of the local server infrastructure or in the cloud.}
    \label{fig:architecture}
\end{figure*}

\subsection{Semantic scene graphs}

Semantic scene graphs describe a 3D scene as a graph consisting of nodes that represent objects (e.g., table, chair, bed) and edges that describe the relationships between these objects (e.g., on top of, inside, controls) \cite{armeni20193d, gu2024conceptgraphs, rotondi20263d}. Relying on dense and redundant 3D scene representations, such as meshes or voxels, makes fine-grained adjustments complex and computationally expensive. Although recent work \cite{hong20233d, jatavallabhula2023conceptfusion, peng2023openscene, xu2024multimodal} embeds semantics in 3D geometry for LLM integration, it restricts dynamic adaptation once the scene is created. Consequently, errors are hardly removed or updated. In contrast, SSG methods disentangle the scene geometry from semantic knowledge, allowing more flexible adjustments later on.

An SSG is typically generated from an RGB-D sequence \cite{hughes2022hydra, rosinol20203d, gu2024conceptgraphs} or directly from segmented 3D point clouds \cite{koch2024open3dsg, wang2023vl, heo2026object}. ConceptGraphs \cite{gu2024conceptgraphs} was the first comprehensive pipeline for generating an SSG from RGB-D images. Edges often encode topological relationships (e.g., on top of, inside, close to, above) \cite{koch2024open3dsg, gu2024conceptgraphs} or, sometimes, metric relationships \cite{linok2025beyond}. Other works consider functional relationships and affordances \cite{rotondi2025fungraph, zhang2025open}. 

Early efforts in SSG generation relied on closed-vocabulary classification. With recent open-vocabulary methods~\cite{gu2024conceptgraphs, deng2024opengraph, werby2024hierarchical, maggio2024clio, li2024llm, bickici2026think}, it is now possible to gain a deeper understanding of the environment without first choosing a use case.

SSG representations are primarily used in downstream robotics applications, such as robot navigation \cite{gu2024conceptgraphs, werby2024hierarchical}, robot manipulation \cite{maggio2024clio, rotondi2025fungraph}, robot task planning \cite{rana2023sayplan} and object grounding \cite{gu2024conceptgraphs, linok2025beyond}. Beyond robotics, SSGs have also been explored for IoT device localization \cite{kolberg2026semantic} and for vibe coding agents \cite{kolberg2026vibecodingrealityrapid}. In this work, we further explore the use of SSG for AR.

\subsection{Scene understanding in AR}

Scene understanding aims at interpreting the semantic information of objects and their environment within a 3D spatial context. This step is crucial to making AR applications aware of the physical environment. Applications include adaptive user interfaces~\cite{cheng2021semanticadapt, lindlbauer2019context, cheng2023interactionadapt}, responsive avatar behaviors~\cite{lang2019semantics}, mixed-reality telepresence~\cite{pabst2025mrunion} or mixed-reality physical behaviors~\cite{han2020live, kari2023scene}. 

Previous work relies on 3D scanning using the built-in capabilities of AR headsets, which lack semantic detection~\cite{shi2025caring}. Other works introduce dedicated reconstruction pipelines that integrate vision-language features into 3D representations~\cite{xu2024multimodal} or project 2D segmentation results onto spatial meshes captured by AR headsets to construct object-level 3D meshes~\cite{lin2025samr}. Recent work leverages the reasoning capabilities of MLLM for more extensive scene understanding in AR~\cite{li2024situationadapt, srinidhi2024xair, dogan2024augmented, yang2025mrpilot}. However, none of these works leverages an SSG that systematically represents the scene as objects characterized by a set of semantic embeddings and relations between these objects. We argue that advances in SSG technology that make robots more autonomous can fuel AR instructions and interfaces for human users. Semantic Reality~\cite{liu2026semantic} is concurrent independent work that investigates a similar direction to ours. However, it infers temporary relations based on task context, lacks explicit support for manual refinement, and is demonstrated only in tabletop-scale scenarios. In contrast, our work builds and maintains an editable, persistent, open-vocabulary SSG for situated assistance in room-scale and multi-room environments.

\subsection{Scene authoring in AR}

We can generate a rich semantic understanding of the environment with automated object detection and semantic segmentation pipelines. However, automated tools for SSG generation are far from perfect and often require manual adjustments. Scene authoring with AR can enhance these automation pipelines by addressing missing or incorrect information. Previous work on AR authoring has considered annotations \cite{agrawal2022hololabel, miksik2015semantic}, scene editing \cite{yue2017scenectrl}, generating assembly instructions \cite{stanescu2022model} and creating AR experiences in physical environments \cite{lacoche2025comparative}. Others have demonstrated mixed-reality scenes with custom virtual objects that complement real-world objects~\cite{tahara2020retargetable, keshavarzi2020scenegen}. ImaginateAR~\cite{lee2025imaginatear} allows users to create, place, and edit object nodes in AR, but does not support explicit authoring or editing of inter-object relationships. 
In contrast to previous work, we focus on human-in-the-loop SSG authoring within the physical environment. By overlaying graph elements onto their corresponding physical objects, users can interactively create, inspect, and modify both object nodes and their relationships in situ.

\section{\rg\ Framework}
\label{sec.rg_framework}

The \rg\ framework makes an SSG available to develop new AR applications. For this purpose, we have created a client-server architecture (\figurename~\ref{fig:architecture}). The client is a mobile AR device that scans the physical environment and provides visualization and interaction capabilities to the user. The server generates the SSG and runs the AI tools required to provide situated intelligence to the client device. This section first gives a high-level overview of the framework and then describes the architecture and its main components in more detail.

\begin{figure*}[t]
    \centering
    \includegraphics[width=\textwidth]{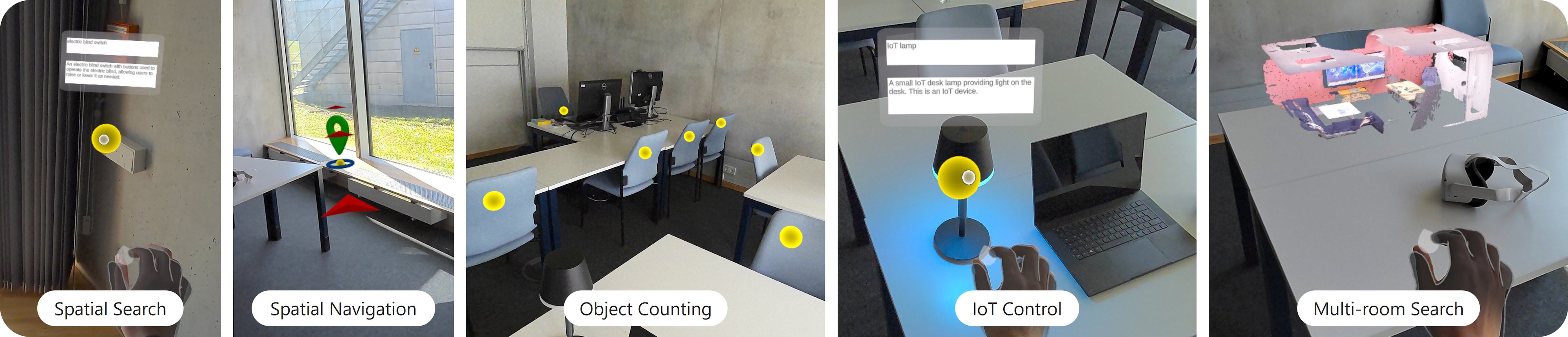}
    \caption{Interaction with the user interface agent in AR: Examples of tasks supported by the \rg\ system.}
    \label{fig:interactions}
\end{figure*}

\begin{figure}[!t]
    \centering

    \begin{minipage}{\columnwidth}
        \centering
        \includegraphics[width=\linewidth]
            {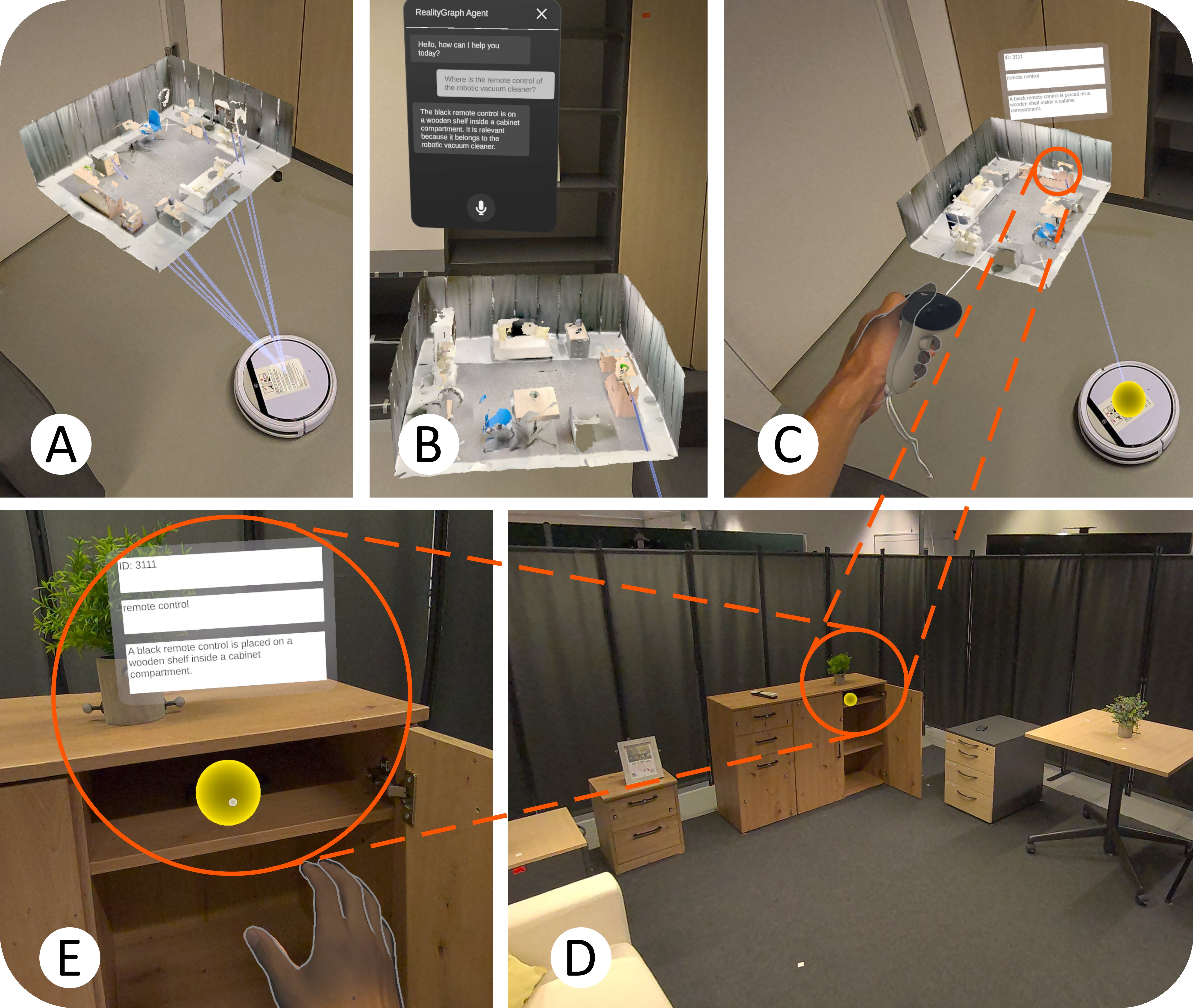}
        \caption{Multi-room search using a world-in-miniature representation. In (A), cross-room semantic edges connect an object in the current room, illustrated here using a robotic vacuum cleaner, to its corresponding parts located in a non-local room. In (B), the user asks the \rg~agent to find a specific object in the other room, such as a remote control. In (C), the agent highlights the relevant cross-room semantic edge connecting the node in the current room to the corresponding object in the non-local room, as well as both connected nodes. In (D) and (E), after physically entering the other room, the user sees the previously highlighted node in the real environment.}
        \label{fig:multi_room_search_demo}
    \end{minipage}

    \vspace{0.5em}

    \begin{minipage}{\columnwidth}
        \centering
        \includegraphics[width=\linewidth]
            {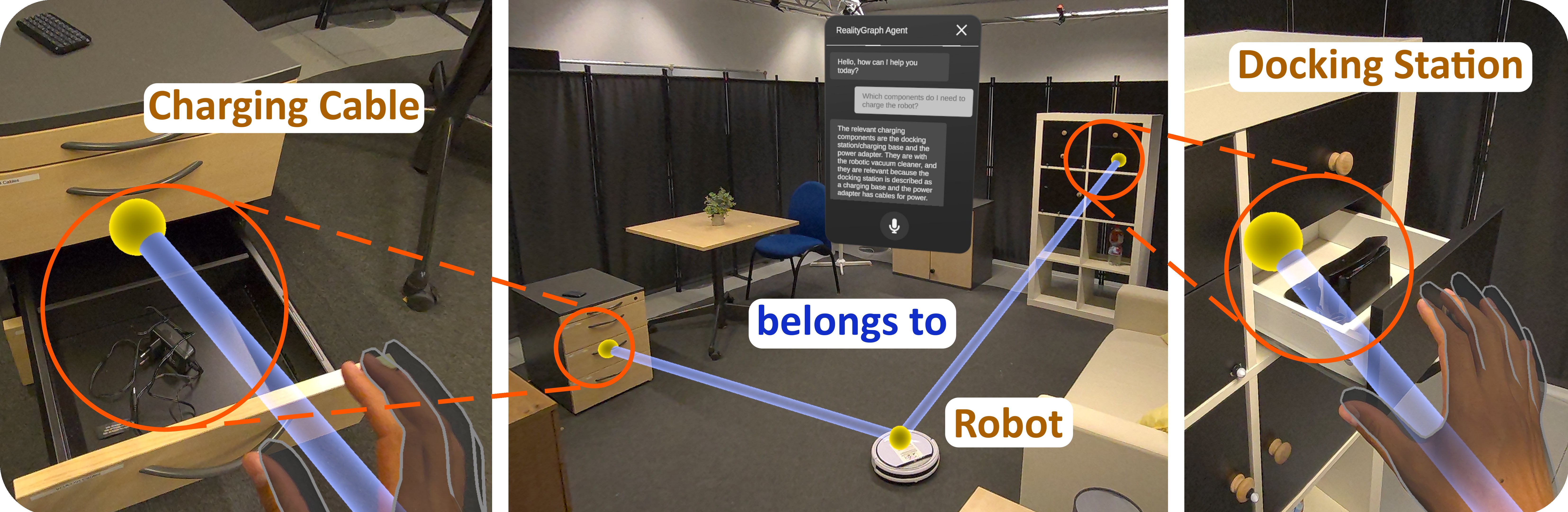}
        \caption{Semantic relationships with hidden objects. The user asks the \rg~agent which components are needed to charge the robot. In response, the semantic relationships between the robot, represented as the parent node, and two hidden child nodes, the charging cable and docking station located in drawers, are highlighted.}
        \label{fig:ar_object_interaction_sem_edge}
    \end{minipage}

\end{figure}

\subsection{System architecture}
The \rg\ framework uses an SSG as the central scene representation for situated AR assistance. At a high level, the framework consists of an SSG generation pipeline, an AR client for user interaction and visualization, an agentic backend for interpreting user requests, and an authoring interface for inspecting and correcting graph elements. The SSG provides a shared representation that can be queried by the backend and visualized or edited in AR. The shared representation contains objects, their spatial relationships, and semantic relationships in the environment, allowing the system to reason about object-centric and relationship-dependent user requests.

The \rg\ server is responsible for generating the SSG and executing the back-end services. The client application is responsible for data acquisition and for presenting guidance to the user. The user's speech is transcribed~\cite{radford2023robust} and sent to the server for fulfillment. The SSG manager is responsible for tracking the state of the graph based on user interactions.

The server uses multiple AI agents, each responsible for one of the services, implemented on top of an LLM. Each agent has its own tools required to perform its tasks. Since one agent can invoke multiple tools, we use an agent router~\cite{yao2023react}, which takes a query as input and invokes the appropriate tool using function calling~\cite{chen2025enhancing}. This pipeline can use an external service to host the LLM or run a local model directly on the server.

The SSG is stored in JSON format locally on the server. Once a request from the backend manager is received, it is processed by the agent, which searches the SSG to generate the response. The output includes the corresponding node ID along with an explanation. This explanation is further refined into a user-friendly response using the LLM and sent back to the client, which can highlight the corresponding nodes based on their identifiers and display the message to the user. The SSG manager component on the client maintains a local copy of the SSG data relevant for the visual user interface (e.g., the position of objects in world space).

\subsection{Semantic scene graph generation}

In this section, we outline the process of generating the SSG. Our approach consists of three key stages: \textit{node generation}, where objects are identified and represented as graph nodes, \textit{edge generation}, which establishes spatial and semantic relationships between nodes, and \textit{dynamic scene authoring}, allowing continuous updates and modifications to the SSG based on evolving observations.

\para{Node generation.}
Given a set of RGB-D keyframes with 6DOF pose annotations obtained from the AR device, we leverage an MLLM to build the SSG.  Incoming RGB-D frames are processed using an open-vocabulary object detector, followed by semantic segmentation primed by the detected objects. The object-level segmentation masks are presented to a vision encoder  to obtain visual features at the object level. The segmented regions are projected back into 3D space to ensure that each node inserted into the SSG is associated with a proper point cloud and a matching feature vector. Geometric and semantic similarity are computed to identify and eliminate duplicate objects. Finally, an LLM is asked to generative descriptive object-level captions. Please see Section~\ref{sec:implementation} for details on node generation.

\para{Edge generation.}
Edges in an SSG define object relationships, structuring the scene into a meaningful graph. We introduce two types of edge: topological edges, which capture \textit{spatial relationships}, and semantic edges, which encode \textit{non-spatial relationships}, such as functional, affordance-based, or conceptual interactions between objects.

Topological edges establish spatial relationships in the SSG. Using the intersection-over-union ratio of the 3D bounding boxes of all object pairs, a dense similarity graph is constructed. This graph is then pruned to retain the most relevant connections, while ensuring scene coherence. To determine the semantic label of each spatial relationship for every edge, the object list is sent along with the annotated frame containing all detected objects to an MLLM. This process identifies context-sensitive spatial relationships between objects in the scene. 

Semantic edges capture affordance-based, conceptual, or functional relationships between objects. These edges can be inferred by prompting an LLM to perform further reasoning. To generate semantic edges, we provide the object list and any existing (topological) edges to the LLM. We use chain-of-thought prompting~\cite{Wei2022} to perform feasibility checks (e.g., size, function, typical usage) and ensure meaningful, non-redundant inferences. The prompt defines relation types and constraints, encouraging stepwise reasoning while minimizing ambiguity. Inferred semantic edges encompass various relationship types:
\begin{itemize}[leftmargin=9pt]\setlength{\itemsep}{0pt}
    \item Affordances: e.g., \textit{supports}, \textit{contains}, \textit{holds}, \textit{covers}
    \item Functional dependencies: e.g., \textit{used for}, \textit{interacts}, \textit{controls}
    \item Common-sense relationships: e.g., \textit{typically near}, \textit{should not be near}, \textit{part of}, \textit{stored in}
    \item Context-dependent relationships: e.g., \textit{co-occurs with}, \textit{affects visibility of}, \textit{provides access to}
\end{itemize}
This structured approach ensures that \rg\ captures not just spatial configurations, but also functional and contextual interplay between objects, enabling a deeper understanding of real-world environments. The resulting graph is stored in separate JSON structures for each element: nodes, topological edges, and semantic edges.

\subsection{Interaction with the semantic scene graph}
\label{sec:interaction}

An AR user interface agent lets the user perform various interactions with the environment represented by the SSG (\figurename~\ref{fig:interactions}). The user invokes a visual chat interface for conversation with the user interface agent. The user's utterances are processed by the back-end and invoke the AR interaction tools described below.

\begin{itemize}[leftmargin=9pt]\setlength{\itemsep}{0pt}
    \item \para{Object interaction.}
The user can inspect objects by pointing to them, which opens a small user interface that displays the label and a brief description of the object. For interacting with objects, we provide two options: direct interaction by clicking on an object to engage with it, or interaction through natural language input enabled by a speech-to-text model. We support both closed text input (e.g., ``Where is X?''), which highlights all instances of X, and open text input (e.g., ``I want something sweet to eat''), which allows for a wider range of responses. We used a sphere to highlight an object~\cite{dogan2024augmented}, since outline highlighting~\cite{xu2024multimodal} can lead to odd shapes if poor and incomplete 3D object scans must be used. In addition to highlighting individual objects, semantic relationships relevant to the query can optionally be highlighted, including those involving hidden objects (\figurename~\ref{fig:ar_object_interaction_sem_edge}).
\item \para{World in miniature.}
We created a scaled version of the 3D scan to serve as a world in miniature~\cite{Stoakley1995} (WIM). The original mesh was scaled down and simplified to allow efficient rendering in the AR environment. The WIM provides the user with a better overview of the scene, especially in environments that span multiple rooms.
\item \para{User interface agent.}
This agent provides high-level spatial reasoning for applications such as inventory planning, maintenance, and smart home control. It shows the applicability of the SSG for enhanced spatial interaction. We implemented the user interface agent using the agentic services shown in \figurename~\ref{fig:architecture} (orange highlights). Each agent is instructed with distinct prompts (detailed in the supplementary material) to reason about user queries. 
\item The \emph{spatial search agent} supports the user in searching for objects within the AR environment. The agent takes a user query as input and highlights objects that match the request. 
\item The \emph{spatial navigation agent} guides the user to the location of a target object by visualizing the shortest path, with arrows displayed on the floor leading to the desired object. 
\item The \emph{object counting agent} provides the number of objects of a given type in the scene and highlights them. 
\item The \emph{control agent} is capable of detecting devices connected to the Internet of Things (IoT) and providing users with the ability to interact with them. To demonstrate this functionality, we integrated a smart desk lamp (Philips Hue), which can be remotely switched on and off, as well as dimmed. We use the agent's router to forward queries to the corresponding tools: \textit{select}, \textit{power}, and \textit{dimming}. 
\item The \emph{multi-room search agent} manages multiple rooms in an aggregated SSG and allows the user to search through the entire spatial dataset. We use the agent's router to identify which room and corresponding SSG are most suitable for answering the user query. A complete example of the multi-room search is shown in \figurename~\ref{fig:multi_room_search_demo}.
\end{itemize}

\begin{figure*}[t]
    \centering
    \includegraphics[width=\textwidth]{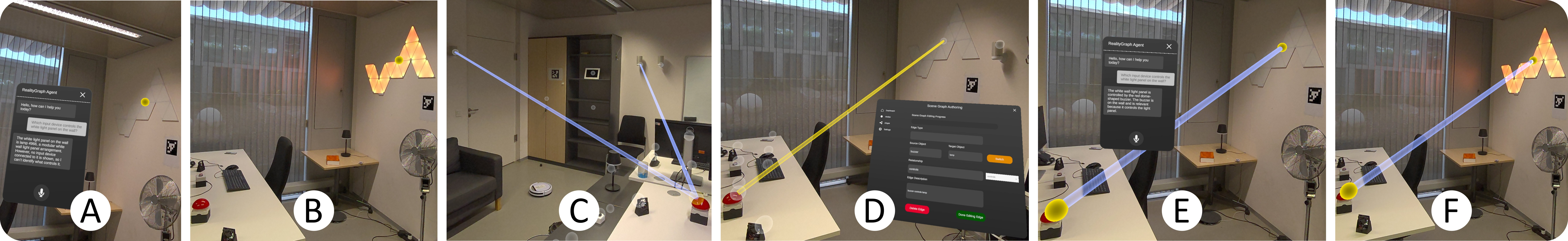}
    \caption{Human-in-the-loop authoring with the \rg\ system. (A) The requested parent–child relation is missing from the SSG. (B) Through trial-and-error interaction with the input devices, the user identifies the correct parent node, in this case, the red buzzer. (C) Incorrect semantic edges are detected in the authoring interface. (D) The user removes incorrect edges and adds the correct one. (E) The \rg~agent visualizes the corrected relation. (F) The correct semantic edge is highlighted, enabling the user to interact with the child node, here a lamp, through its corresponding parent node. The updated relation is retained for subsequent interactions.}
    \label{fig:hitl_authoring}
\end{figure*}

\begin{figure}[t]
    \centering
    \includegraphics[width=\columnwidth]{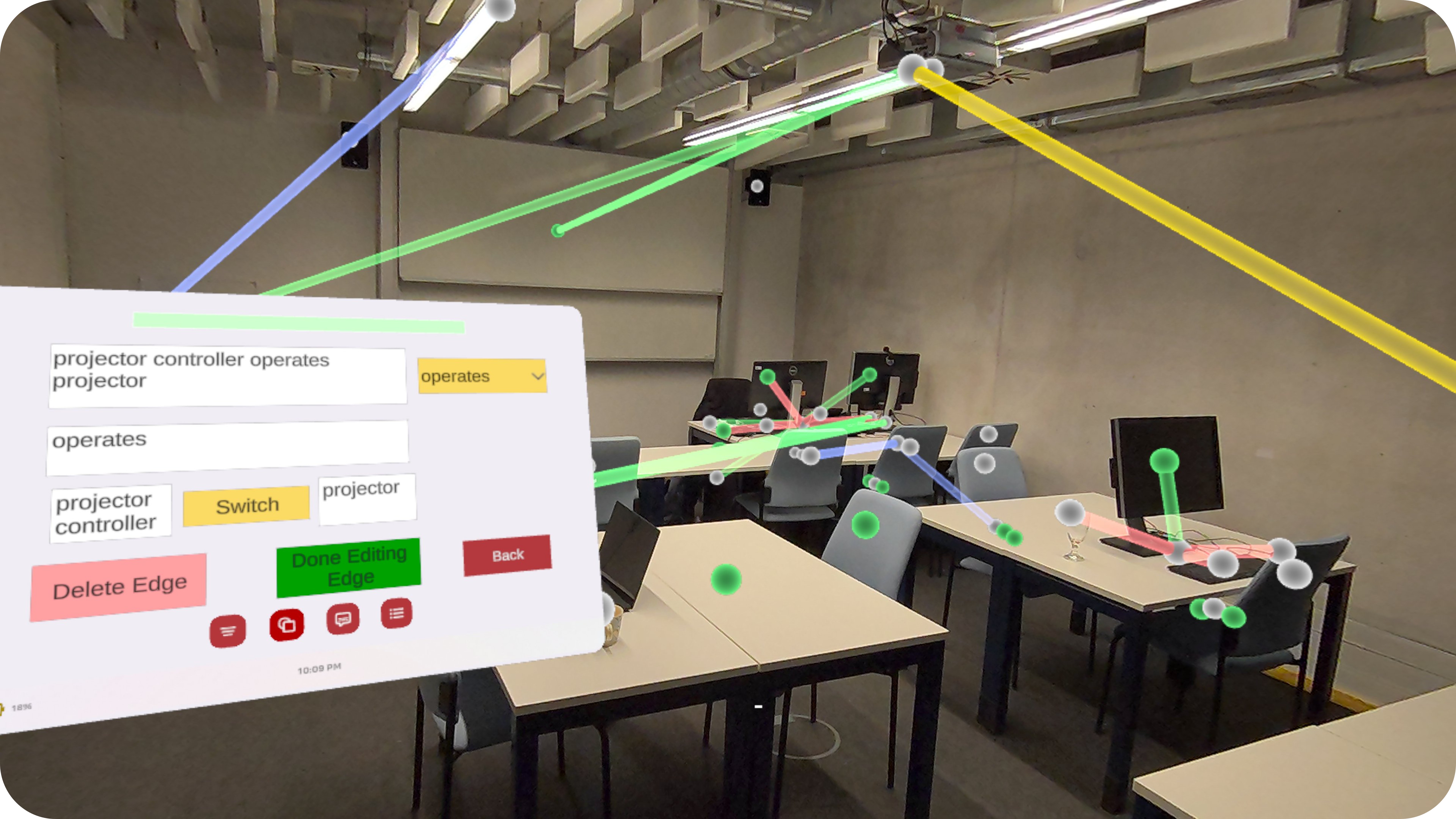}
    \caption{AR Authoring Interface.}
    \label{fig:ar_authoring_interface}
\end{figure}

\subsection{Semantic scene graph authoring}

Since the automated pipeline is not always accurate, users need the ability to edit the generated SSG. To address this requirement, we extended the AR interface with editing tools that enable users to refine the predicted nodes and edges, or delete incorrect ones, when they spot them. Users can add new nodes or edges to the graph. We designed an interface that covers basic authoring and annotation tasks:
\begin{itemize}[leftmargin=9pt]\setlength{\itemsep}{0pt}
\item 
\textit{Confirm} correct nodes and edges
\item 
\textit{Update} nodes and edges, including tag, caption, position, object order, and relationship for edges
\item 
\textit{Create} new nodes and edges 
\item 
\textit{Delete} nodes and edges
\end{itemize}
The authoring interface (\figurename~\ref{fig:ar_authoring_interface}) uses the AR headset to present the SSG overlaid as a 3D node-and-link diagram in the physical environment, making it more intuitive for users to understand the graph and identify problems. To update the position of a node, the user simply drags the node to the desired position. 

The interface has a toolbar to create nodes and edges, and view configuration options to filter elements by type to reduce clutter. When selecting a physical object in the scene, the related semantic information is displayed immediately in the node panel. To edit a node tag or caption, the user summons a keyboard to make the desired changes. 

For edges, the user can either change the relationship type or flip the subject/object roles in (e.g., correcting ``table on top of laptop'' to ``laptop on top of table''). Additional tools remove nodes and edges or confirm their correctness. 

The use of the editing tools can be interleaved with normal interaction with the SSG, as described in section~\ref{sec:interaction}. Once users detect a problem, for example, if an incorrect or incomplete answer is given, they can invoke the editing tools to fix the problem on the spot. The human-in-the-loop authoring process is illustrated in detail in \figurename~\ref{fig:hitl_authoring}.

\section{Implementation}
\label{sec:implementation}

In this section, we discuss the implementation of \rg. For the generation of basic nodes and topological edges, we built on the ConceptGraphs pipeline \cite{gu2024conceptgraphs}. In the configuration used in our experiments, ConceptGraphs was modified to work with YOLO\_World \cite{cheng2024yolo} as an open-vocabulary object detector, SAM 3\cite{carion2026sam} for semantic segmentation, and CLIP \cite{radford2021learning} as the vision encoder. The back-projected segmented regions were refined by clustering with DBSCAN~\cite{DBSCAN}. Object-level captions are generated with GPT-4o. 

Note that ConceptGraphs and other SSG frameworks combine many existing machine learning tools (object detection, segmentation, embedding etc.) and make a research contribution only on certain aspects of the pipeline, rather than creating a new pipeline from scratch. We follow this tradition by improving ConceptGraphs. Specifically, \rg\ adds semantic edge generation using an LLM with chain-of-thought prompting, and uses these semantic edges in the subsequent AR interaction.

We used an iPad Pro (11-inch, third generation) with the Record3D\footnote{https://record3d.app/} app to scan the environment. For the experiments, we used a video see-through head-mounted display (HMD), the Meta Quest~3. We implemented the \rg\ client using Unity (v2022.3.11f1). For development, we used the Meta XR SDK (v69.0.0), the Meta XR Interaction SDK (v69.0.0), and the Meta MR Utility Kit (v69.0.0). We used spatial anchors to store the registration between multiple sessions. 

The \rg\ server software was run on a workstation-class computer equipped with an AMD Ryzen 7 7700X CPU, an NVIDIA GeForce RTX 4080 SUPER GPU, and 64 GB RAM. The server software was implemented in Python (v3.10) using Flask. We used a Lenovo Legion Pro 5 laptop with an Intel Core i9-14900HX CPU, an NVIDIA GeForce RTX 4070 GPU, 32 GB of RAM, Windows 11, and a 16-inch display for segmentation and all retrieval experiments. We used the OpenRouter service for the LLaMA model and hosted all experiments using on DeepInfra.

The client application runs on the Meta Quest 3. Speech input is transcribed locally on the client using OpenAI Whisper~\cite{radford2023robust}, and only the transcribed text is sent to the backend server for processing.

The backend server implements the agentic architecture described in Section~\ref{sec.rg_framework}. It receives the transcribed user request from the Quest client, routes it to the corresponding service agent, executes the required tools, and returns the result to the client for visualization in AR. In our prototype, language-based reasoning is performed using GPT-4o through an external LLM service (OpenAI).

\section{Evaluation of Scene Graph Generation}
\label{sect:generation_eval}

We evaluate \rg\ on four technical benchmarks to demonstrate its ability to encode both geometric and semantic information within nodes, as well as its capacity to answer complex queries.

\subsection{Open-vocabulary 3D semantic segmentation}

We followed the evaluation protocol of Gu et al.~\cite{gu2024conceptgraphs}, for which we conducted the experiments on the Replica dataset \cite{straub2019replica} using the eight scenes (\textit{room} 0-2, \textit{office} 0-4). We extracted all class names that exist in the scene and used prompts of the form ``\textit{an image of \texttt{<class name>}}''. We compute CLIP features for each cropped object view and average them across all crops of the same object, followed by normalization. We then calculate the cosine similarity of CLIP text embeddings per class and CLIP embeddings per object. Finally, we report mAcc as the class-mean recall and f-mIoU as the frequency-weighted mean intersection over union in \tablename~\ref{tab:sem_seg_eval}. The results show that our pipeline outperforms other zero-shot methods in 3D open-vocabulary segmentation.

\newcolumntype{Y}{>{\centering\arraybackslash}X}

\begin{table}[t]
    \centering
    \caption{Results for open-vocabulary 3D semantic segmentation. We report
the mAcc and F-mIoU metrics (\%).}
    \label{tab:sem_seg_eval}
    \small
    \begin{tabularx}{\columnwidth}{lYY}
        \toprule
        \textbf{Methods} & \textbf{mAcc} & \textbf{F-mIoU} \\
        \noalign{\hrule height 1pt}
        MaskClip~\cite{dong2023maskclip} & 4.53 & 0.94 \\
        Mask2former~\cite{cheng2022masked} + CLIP~\cite{radford2021learning} & 10.42 & 13.11 \\
        ConceptFusion~\cite{jatavallabhula2023conceptfusion} & 24.16 & 31.31\\
        ConceptFusion~\cite{jatavallabhula2023conceptfusion} + SAM~\cite{kirillov2023segment} & 31.53 & 38.70\\
        ConceptGraphs~\cite{gu2024conceptgraphs} & 40.63 & 35.95\\
        ConceptGraphs-Detector~\cite{gu2024conceptgraphs} & 38.72 & 35.82\\
        BBQ~\cite{linok2025beyond} & 42.76 & 44.53 \\
        \textbf{RealityGraph (ours)} & \textbf{43.47} & \textbf{55.28} \\
        \bottomrule
    \end{tabularx}
\end{table}

\newcolumntype{Y}{>{\centering\arraybackslash}X} 

\begin{table}[t]
    \centering
    \caption{The grounding accuracy evaluated on the ScanRefer dataset reveals that \rg\ outperforms state-of-the-art methods.}
    \label{tab:scanrefer_grounding}
    \small
    \begin{tabularx}{\columnwidth}{lYY}
        \toprule
        \textbf{Methods} & \textbf{A@0.25} & \textbf{A@0.5} \\
        \noalign{\hrule height 1pt}
        LERF~\cite{kerr2023lerf} & 4.4 & 0.3 \\
        OpenScene~\cite{peng2023openscene} & 13.0 & 5.1 \\
        LLM-Grounder~\cite{yang2024llm} & 17.1 & 5.3 \\
        BBQ~\cite{linok2025beyond} & 19.4 & 11.6 \\
        \textbf{RealityGraph (ours)} & \textbf{56.5} & \textbf{36.1} \\
        \noalign{\hrule}
        \textbf{RealityGraph-gpt-5.1 (ours)} & 60.1 & 36.9 \\
        \bottomrule
    \end{tabularx}
\end{table}

\newcolumntype{Y}{>{\centering\arraybackslash}X}
\begin{table*}[t]
    \centering
    \caption{Grounding accuracy on Nr3D/Sr3D+ datasets on a selected subset of scenes used in BBQ \cite{linok2025beyond}.}
    \label{tab:nr3d_results}
    \small{
    \setlength{\tabcolsep}{4pt}
    \newcommand{\blank}{\phantom{00.0}}
    \begin{tabular}{lcccccccccc}
        \toprule
        \multicolumn{11}{c}{\textbf{Nr3D}}\\[2pt]
        \noalign{\hrule}
        \multirow{2}{*}{\textbf{Methods}} &
        \multicolumn{2}{c}{\textbf{Overall}} &
        \multicolumn{2}{c}{\textbf{Easy}} &
        \multicolumn{2}{c}{\textbf{Hard}} &
        \multicolumn{2}{c}{\textbf{View Dep.}} &
        \multicolumn{2}{c}{\textbf{View Indep.}} \\
        & A@0.1 & A@0.25 & A@0.1 & A@0.25 & A@0.1 & A@0.25 & A@0.1 & A@0.25 & A@0.1 & A@0.25 \\
        \noalign{\hrule height 1pt}
        OpenFusion~\cite{yamazaki2024open}     & 10.7 & 1.4 & 12.9 & 1.4 & 5.1 & 1.5 & 8.5 & 0.0 & 11.4 & 1.9 \\
        ConceptGraphs~\cite{gu2024conceptgraphs}  & 16.0 & 7.2 & 18.7 & 9.2 & 9.1 & 2.0 & 12.7 & 4.2 & 17.0 & 8.1 \\
        BBQ~\cite{linok2025beyond}            & 28.3 & 19.0 & 30.5 & 21.3 & 22.8 & 13.2 & 23.6 & 18.2 & 29.8 & 19.3 \\
        \textbf{RealityGraph (ours)}  & \textbf{46.9} & \textbf{39.8} & \textbf{49.8} & \textbf{43.0} & \textbf{39.6} & \textbf{31.5} & \textbf{49.7} & \textbf{41.8} & \textbf{46.1} & \textbf{39.1} \\
        \noalign{\hrule}
        \textbf{RealityGraph-gpt-5.1 (ours)}  & 45.9 & 40.1 & 50.2 & 44.8 & 35.0 & 27.9 & 45.5 & 38.2 & 46.1 & 40.6 \\
        \bottomrule
    \end{tabular}
    \vspace{4pt}
    \begin{tabular}{lcccccccccc}
        \toprule
        \multicolumn{11}{c}{\textbf{Sr3D+}}\\[2pt]
        \noalign{\hrule}
        \multirow{2}{*}{\textbf{Methods}} &
        \multicolumn{2}{c}{\textbf{Overall}} &
        \multicolumn{2}{c}{\textbf{Easy}} &
        \multicolumn{2}{c}{\textbf{Hard}} &
        \multicolumn{2}{c}{\textbf{View Dep.}} &
        \multicolumn{2}{c}{\textbf{View Indep.}} \\
        & A@0.1 & A@0.25 & A@0.1 & A@0.25 & A@0.1 & A@0.25 & A@0.1 & A@0.25 & A@0.1 & A@0.25 \\
        \noalign{\hrule height 1pt}
        OpenFusion~\cite{yamazaki2024open}     & 12.6 & 2.4 & 14.0 & 2.4 & 1.3 & 1.3 & 3.8 & 2.5 & 13.7 & 2.4 \\
        ConceptGraphs~\cite{gu2024conceptgraphs}  & 13.3 & 6.2 & 13.0 & 6.8 & 16.0 & 1.3 & 15.2 & 5.1 & 13.1 & 6.4 \\
        BBQ~\cite{linok2025beyond}            & 34.2 & 22.7 & 34.3 & 22.7 & 33.3 & 22.7 & 32.9 & 20.3 & 34.4 & 23.0 \\
        \textbf{RealityGraph (ours)}       & \textbf{46.3} & \textbf{43.1} & \textbf{45.6} & \textbf{42.7} & 
        \textbf{52.0} & \textbf{46.7} & \textbf{46.8} & \textbf{44.3} & \textbf{46.2} & \textbf{43.0} \\
        \noalign{\hrule}
        \textbf{RealityGraph-gpt-5.1 (ours)}       & 47.2 & 44.5 & 45.9 & 43.5 & 57.3 & 52.0 & 45.6 & 43.0 & 47.4 & 44.7 \\
        \bottomrule
    \end{tabular}
    }
\end{table*}

\begin{table*}[t]
    \centering
    \caption{Graph edge ablation study on Nr3D dataset (GT objects).}
    \label{tab:retrieval_ablation}
    \resizebox{0.9\textwidth}{!}{%
    \begin{tabular}{c|c|c|c|c|c|c|c}
        \toprule
        \textbf{Method} & 
        \textbf{Model} & 
        \textbf{Edge} &
        \makecell{\textbf{R@1}\\\textbf{(Overall)}} & 
        \makecell{\textbf{R@1}\\\textbf{(Easy.)}} & 
        \makecell{\textbf{R@1}\\\textbf{(Hard.)}} & 
        \makecell{\textbf{R@1}\\\textbf{(View Dep.)}} & 
        \makecell{\textbf{R@1}\\\textbf{(View Indep.)}} \\
        \noalign{\hrule height 1pt}
        MLLM (30) & Llama 4 Maverick & - & 38.3 & 43.2 & 25.5 & 34.1 & 39.5\\
        RealityGraph & Llama 4 Maverick & - & 63.6 & 69.5 & 48.4 & 47.6 & 68.6\\
        RealityGraph & Llama 4 Maverick & Topological & \textbf{71.9} & \textbf{78.1} & 55.7 & \textbf{54.9} & 77.2\\
        RealityGraph & Llama 4 Maverick & Semantic & 69.0 & 73.9 & 56.2 & 50.6 & 74.7\\
        RealityGraph & Llama 4 Maverick & Topological + Semantic & 71.2 & 76.1 & \textbf{58.3} & 50.6 & \textbf{77.6}\\
        \noalign{\hrule height 1pt}
        MLLM (30) & GPT-5.1 & - & 45.2 & 51.4 & 29.2 & 39.0 & 47.1 \\
        MLLM (200) & GPT-5.1 & - & 44.3 & 51.2 & 26.6 & 42.1 & 45.1\\
        RealityGraph & GPT-5.1 & - & 68.4 & 74.9 & 51.6 & 53.0 & 73.2\\
        RealityGraph & GPT-5.1 & Topological & 74.1 & \textbf{80.5} & 57.3 & 61.0 & 78.1\\
        RealityGraph & GPT-5.1 & Semantic & 72.6 & 78.9 & 56.2 & 61.0 & 76.2\\
        RealityGraph & GPT-5.1 & Topological + Semantic & \textbf{75.5} & 80.3 & \textbf{63.0} & \textbf{62.2} & \textbf{79.7}\\
        \bottomrule
    \end{tabular}
    }
\end{table*}

\subsection{Open-vocabulary 3D object grounding}

\begin{figure*}[t]
    \centering
    \includegraphics[width=\textwidth]{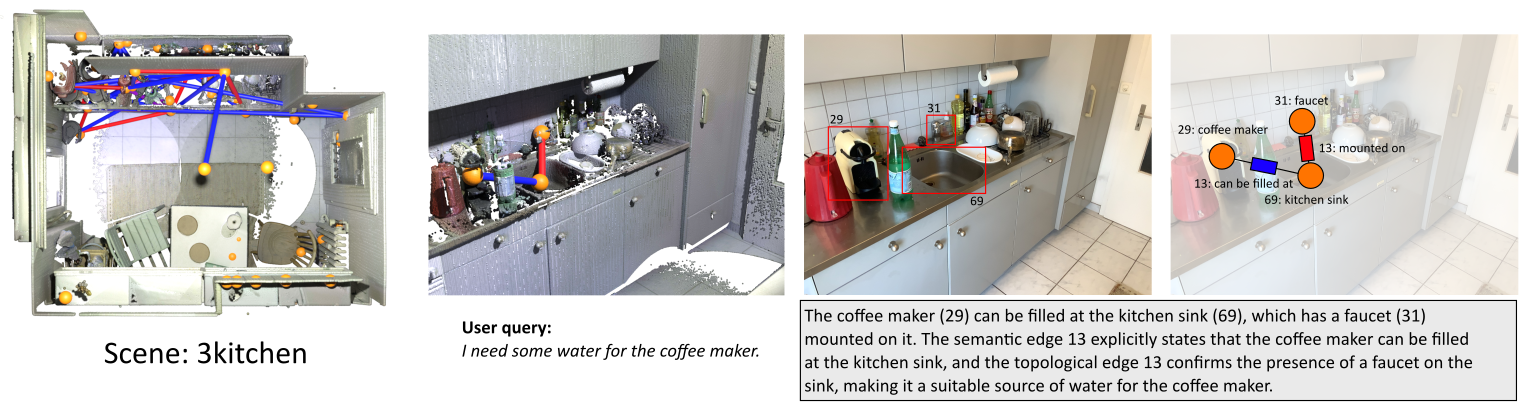}
    \caption{Qualitative example of 3D object grounding on the FunGraph3D dataset. The example demonstrates how the model can jointly leverage topological and semantic edges from the SSG to support its reasoning and generate a higher-quality response.}
    \label{fig:qual_results}
\end{figure*}

For the evaluation of object grounding, we followed the evaluation protocol of Linok et al.~\cite{linok2025beyond}. Hence, we used eight ScanNet scenes (\textit{0011\_00}, \textit{0030\_00}, \textit{0046\_00}, \textit{0086\_00}, \textit{0222\_00}, \textit{0378\_00}, \textit{0389\_00}, \textit{0435\_00}). We compare our method with the baseline methods OpenFusion \cite{yamazaki2024open}, ConceptGraphs \cite{gu2024conceptgraphs}, BBQ \cite{linok2025beyond}, LERF \cite{kerr2023lerf}, OpenScene \cite{peng2023openscene}, and LLM-Grounder \cite{yang2024llm}. The experiments were conducted on challenging QA benchmarks for the evaluation of object grounding, namely NR3D/SR3D+ \cite{achlioptas2020referit3d} and ScanRefer \cite{chen2020scanrefer}. Across all eight selected ScanNet scenes, we evaluated our method on 699 queries from NR3D, 661 queries from SR3D+, and 720 queries from ScanRefer. We conducted all the experiments using GPT-4o \cite{gpt4o} (\textit{gpt-4o-2024-08-06}) which is supported by all the baseline methods. One additional experiment was conducted with GPT-5.1 (\textit{gpt-5.1-2025-11-13}), to demonstrate how the improved reasoning capabilities of the newer models impact the results. The results are reported in \tablename~\ref{tab:scanrefer_grounding} for ScanRefer and in \tablename~\ref{tab:nr3d_results} for NR3D/SR3D+. We show that our method performs best in all three benchmarks. Additionally, we present a qualitative result (\figurename~\ref{fig:qual_results}) that highlights the synergy between topological and semantic edges for reasoning on FunGraph3D~\cite{zhang2025open}.

\subsection{Benefit of semantic relationships for retrieval}

We further conducted an ablation study to evaluate the impact of topological and semantic edges on retrieval performance, comparing against a node-only setting without edges. In addition, we included a na\"ive MLLM baseline to compare with the SSG approach. In the na\"ive approach, we provided the image frames directly to an MLLM, along with a list of objects present in the corresponding scene, including labels and identifiers.
We used Llama 4 Maverick \cite{meta_llama4_modelcard_2025} and GPT-5.1 \cite{openaigpt512025} (\textit{gpt-5.1-2025-11-13}) in this study. Llama had a limit of 30 images, denoted as MLLM (30), and GPT had a limit of 200 images, denoted as MLLM (200).

The results shown in \tablename~\ref{tab:retrieval_ablation} indicate that using a consistent 3D scene representation in the form of an SSG improves retrieval performance by a large margin compared to a na\"ive MLLM approach. Enhancing the graph with edges further improves retrieval performance, as it supports the reasoning capabilities of the LLM. The best performance was achieved when topological and semantic edges were used together, which clearly indicates that they complement each other effectively.

\subsection{Benefit of SSG authoring for retrieval}

To evaluate the effectiveness of our scene graph authoring, we perform a query-answer-based evaluation \cite{gu2024conceptgraphs}.
This evaluation was motivated by our observation that SSG literature mentions that automatic SSG generation has an error rate, but never discusses any measures to correct them. It is silently assumed that errors can be tolerated, but no mitigation or correction strategies are discussed. We wanted to demonstrate that fixing errors on the fly has a beneficial effect. We integrated the SSG editing tools into our AR interface, with the intention of creating a fluid user experience~\cite{elmqvist2011fluid, liu2025reality}. Note that we only study the measurable effects of editing on SSG quality, not the editing approach itself. For example, a desktop editor could be used instead of our AR interface.

We collected data from 12 participants, three female and nine male, aged 22--39 ($\mu = 28$, $\sigma = 4.55$). Most of the participants had a computer science background (83.3\%) and previous AR/VR experience (91.7\%); 58.3\% were familiar with the concept of an SSG. The participants edited the SSG directly in AR. The data collection was conducted in two rooms: \textit{Seminar} (41.1 m$^2$, 64 objects) and \textit{Meeting} (15.6 m$^2$, 26 objects), with half of the participants editing the SSG in each room. To keep data collection within a reasonable time frame, participants focused on the part of the room that contains the core objects. They improved graph accuracy by editing node tags, captions and positions, modifying edge relationships, swapping the order of objects in relationships, and creating or removing nodes and edges. For broad coverage, we built an automatic QA pipeline (detailed in the supplementary material) inspired by existing work on Question Answering benchmarks \cite{yang2025thinking,Scanqa} that uses templates to generate questions from nodes and edges. The questions span four key categories: cardinality (``How many chairs are in the scene?''), spatial (``Is the laptop on top of the desk?''), retrieval (``Which object would help me make a call?'') and semantic reasoning (``What is used to control the TV?''). The automatically generated questions undergo an initial LLM-based filtering step to identify ambiguous or irrelevant
questions, followed by manual filtering to further refine the benchmark. The answers are subsequently validated against
the ground truth using an LLM. We report Recall@1 scores for each reasoning category. This pipeline provides a quantitative and interpretable measure of how authoring enhances the utility of the scene graph for downstream reasoning tasks.

For the evaluation, we used the Student's t-test for data that were normally distributed; otherwise, we used Wilcoxon's signed-rank test. We compared the AR Authoring interface in each room with the baseline (SSG without authoring) of the corresponding room. The results of the quantitative evaluation show that authoring can significantly improve the SSG (\tablename~\ref{tab:authoring_task_stats}).
In the room \textit{Seminar}, cardinality ($p=0.008$), retrieval ($p=0.031$), semantic ($p=0.008$), and the average ($p=0.003$) are significantly better than the baseline. For \textit{Meeting}, the results are similar to those of \textit{Seminar}, showing a significant improvement in the SSG in cardinality ($p=0.004$), retrieval ($p = 0.030$), and average ($p=0.032$).

In addition, we calculated how frequently edges were used throughout the entire question-answering process. We excluded the counting metric for this analysis, as we only considered the nodes for counting to keep the context length shorter. The total percentage of questions answered in \textit{Seminar} that involve any edge is $\mu=78.8$ ($\sigma=6.4$). For topological edges, it is $\mu=69.2$ ($\sigma=12.7$), and for semantic edges, it is $\mu=53.2$ ($\sigma=10.4$). Similarly, in \textit{Meeting} usage of any edge is $\mu=62.0$ ($\sigma=3.8$), for topological edges $\mu=37.5$ ($\sigma=4.6$), for semantic edges $\mu=43.5$ ($\sigma=3.8$).

\begin{table}[t]
    \centering
    \caption{Quantitative Evaluation: Comparison SSG Authoring in AR and SSG without Authoring in Recall@1 scores. Mean $\mu$, standard deviation $\sigma$, and $p$-values indicating statistical significance. Effect sizes are reported through the rank-biserial correlation $r$ for Wilcoxon´s signed-rank test and through Cohen's $d$ for Student's t-tests.}
    \label{tab:authoring_task_stats}
    \small
    \setlength{\tabcolsep}{3pt}
    \resizebox{\columnwidth}{!}{
    \begin{tabular}{@{}ccccccc@{}}
        \toprule
        \multicolumn{2}{c}{\textbf{Authoring}} &
        \textbf{Cardinality} & \textbf{Spatial} & \textbf{Retrieval} & \textbf{Semantic} & \textbf{Average} \\
        \midrule
        \multirow[c]{3}{*}[1ex]{\rotatebox[origin=c]{90}{Seminar}}
        & \begin{tabular}{@{}c@{}}AR \end{tabular} &
        \begin{tabular}{@{}c@{}}$\mu = 0.47$ \\ $\sigma = 0.14$ \\ $\bm{p = 0.008}$ \\ $d = 1.73$ \end{tabular} &
        \begin{tabular}{@{}c@{}}$\mu = 0.76$ \\ $\sigma = 0.11$ \\ $p = 0.102$ \\ $d = 0.816$\end{tabular} &
        \begin{tabular}{@{}c@{}}$\mu = 0.81$ \\ $\sigma = 0.13$ \\ $\bm{p = 0.031}$ \\ $r = 1.0$\end{tabular} &
        \begin{tabular}{@{}c@{}}$\mu = 0.77$ \\ $\sigma = 0.24$ \\ $\bm{p = 0.008}$ \\ $d = 1.74$\end{tabular} &
        \begin{tabular}{@{}c@{}}$\mu = 0.70$ \\ $\sigma = 0.13$ \\ $\bm{p = 0.003}$ \\ $d = 2.24$
        \end{tabular} \\
        \cmidrule(lr){2-7}
        & None &
        \begin{tabular}{@{}c@{}}$0.23$ \\ \end{tabular} &
        \begin{tabular}{@{}c@{}}$0.67$ \\ \end{tabular} &
        \begin{tabular}{@{}c@{}}$0.42$ \\ \end{tabular} &
        \begin{tabular}{@{}c@{}}$0.36$ \\ \end{tabular} &
        \begin{tabular}{@{}c@{}}$0.42$ \\ \end{tabular} \\
        \midrule
        \multirow[c]{3}{*}[1ex]{\rotatebox[origin=c]{90}{Meeting}}
        & \begin{tabular}{@{}c@{}}AR\end{tabular} &
        \begin{tabular}{@{}c@{}}$\mu = 0.63$ \\ $\sigma = 0.16$ \\ $\bm{p = 0.004}$ \\ $d = 2.04$ \end{tabular} &
        \begin{tabular}{@{}c@{}}$\mu = 0.68$ \\ $\sigma = 0.13$ \\ $p = 0.809$ \\ $d = 0.104$ \end{tabular} &
        \begin{tabular}{@{}c@{}}$\mu = 0.84$ \\ $\sigma = 0.08$ \\ $\bm{p = 0.030}$ \\ $d = 1.22$ \end{tabular} &
        \begin{tabular}{@{}c@{}}$\mu = 0.77$ \\ $\sigma = 0.12$ \\ $p = 0.174$ \\ $r = -1.0$ \end{tabular} &
        \begin{tabular}{@{}c@{}}$\mu = 0.73$ \\ $\sigma = 0.07$ \\ $\bm{p = 0.032}$ \\ $d = 1.2$ \end{tabular} \\
        \cmidrule(lr){2-7}
        & None &
        \begin{tabular}{@{}c@{}}$0.30$ \\ \end{tabular} &
        \begin{tabular}{@{}c@{}}$0.67$ \\ \end{tabular} &
        \begin{tabular}{@{}c@{}}$0.75$ \\ \end{tabular} &
        \begin{tabular}{@{}c@{}}$0.88$ \\ \end{tabular} &
        \begin{tabular}{@{}c@{}}$0.65$ \\ \end{tabular} \\
        \bottomrule
    \end{tabular}
   }
\end{table}

\section{Evaluation of AR user interface agent}
\label{sect:study_interaction}

We conducted a number of exploratory user studies to complement the technical evaluation reported in Section~\ref{sect:generation_eval}.

In our first exploratory user study, we wanted to evaluate the \rg\ system as perceived by a human interacting with the user interface agent. We wanted to find out if an SSG enhances the interaction and provides support in completing complex tasks and queries, which require deeper reasoning of the relationships of present objects. 
Given the exploratory nature of guidance provided by LLM agents in the real world, we were primarily interested in the overall user experience of our guidance interface. At the moment, we feel it is unclear what our interface could be more formally compared to, and we leave such a comparison to future work.

\subsection{Study setup}

\para{Design and tasks.}
We assigned the users the following five tasks that they had to complete with the help of the user interface agent:

(T1) \textit{Spatial search.} The user is instructed to find a target object. A single search task may include multiple targets. This task is motivated by the frequent need to quickly locate misplaced objects. We asked the user to make indirect requests when searching for specific target objects, such as identifying the object that controls the window blinds (the electric switch for the blinds). This task evaluates whether the agent uses the edges to identify the target object. 

(T2) \textit{Spatial navigation.} The user is asked to find a single object and move to its location. A navigation path to the target object is visualized. This task includes search functionality, but additionally triggers a path planning and navigation service, which allows the user to move with greater ease in larger environments. 

(T3) \textit{Object counting.} We ask the user to count certain objects in the scene. The user must identify the number per object class, including speakers, monitors, and laptops.

(T4) \textit{IoT control.} The user is first instructed to locate the IoT device, a smart lamp. Second, they should turn on the lamp using natural language; third, they must adjust the dimming level from 100\% to 50\%, and fourth, turn it off. 
 
(T5) \textit{Multi-room search.} This task uses an SSG in a larger-scale environment that cannot be seen directly. The user is asked to search for an object in the current room, but that object is not available. Therefore, the user is instructed to search in a different room, which is made available as a world-in-miniature view, enabling the user to search for the object from a bird's eye perspective. 

\para{Participants.}
For this study, we recruited 12 participants (all male), aged 21--38 ($\mu = 25.42$, $\sigma = 4.05$), with a background in computer science (75\%), robotics (8.3\%), mechatronics (8.3\%), and geography (8.3\%). All participants received monetary compensation. Nine (75.0\%) of our participants were Asian; two (16.7\%) were European, and one (8.3\%) was Latin American. Of the 12 participants, seven (58.3\%) reported having prior AR/VR experience, while five (41.7\%) had none. Five participants (41.7\%) used an AR device less than one to three times a month; five (41.7\%) had never used one; one (8.3\%) used it one to three times a week, and one (8.3\%) used it 1--3$\times$ per month.

\para{Metrics.}
The human-AI language-based interaction evaluation (HALIE) framework \cite{lee2023evaluating} was used to assess the overall interaction with \rg. This questionnaire comprises 12 items distributed across eight subscales: helpfulness, enjoyment, satisfaction, responsiveness, ease, change, description, and comparison. We used a simplified version of the HALIE survey to evaluate the interactions for the individual tasks, including helpfulness (``The AI tool was helpful in completing this task''), efficiency (``I was able to complete the task efficiently with the help of the AI tool''), information retrieval (``The AI tool provided useful information relevant to this specific task''), user confidence and trust (``I felt confident in my actions during this task because of the AI tool's guidance'') and usability (``The interaction with the AI tool during this task was smooth and intuitive'').

\para{Procedure.}
The study was approved by the university ethics board. The participants first received a comprehensive overview of the study, which included details of the procedure and the underlying scientific objectives. They were asked to review and sign a consent form, confirming that they had been informed about the study procedure and that their data would be collected and recorded anonymously. Following this introduction, the participants completed a demographic questionnaire.

The users were trained to interact with \rg\ through a tutorial, followed by a trial phase in which the participants were asked to complete the five tasks. The study was held in a seminar room. 

After each task, users were asked to complete a questionnaire on human-AI interaction. After the trial, users were asked to complete the HALIE questionnaire, which included additional open-ended questions. A short interview was conducted afterwards, where users were again asked what they liked or disliked and how to improve the system.

\begin{figure}[t]
    \centering
    \includegraphics[height=7cm]{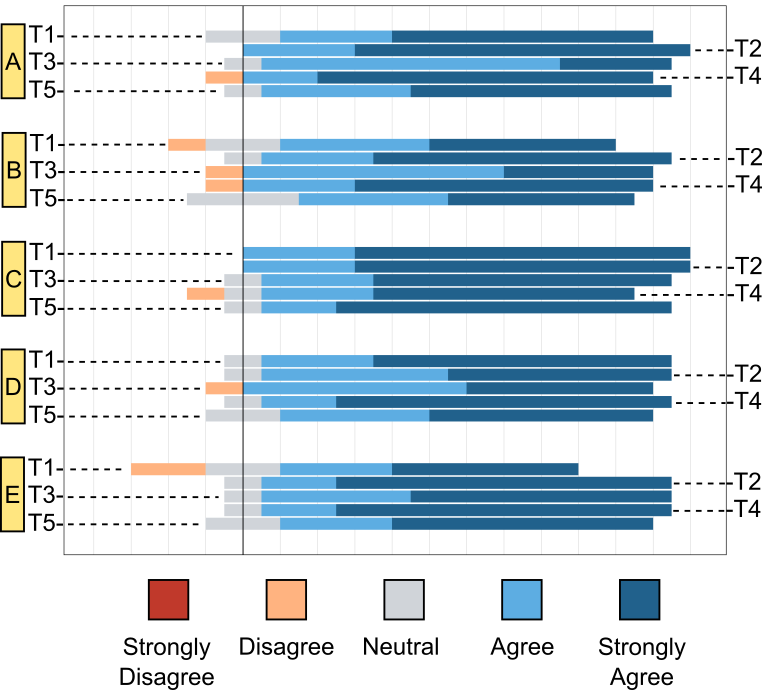}
    \caption{Results of the simplified HALIE survey, broken down into individual tasks T1--T5 and questions A--E. A: \textit{Helpfulness}, B: \textit{Efficiency}, C: \textit{Information retrieval}, D: \textit{User confidence and trust}, E: \textit{Interaction quality and usability}.}
    \label{fig:task_survey}
\end{figure}

\subsection{Results}

\para{Task survey} 
\figurename~\ref{fig:task_survey} shows that, in all tasks and metrics, $89\%$ of the responses either agreed ($29,7\%$) or strongly agreed ($59,3\%$) with the questionnaire statements. Only in $2.7\%$ of the cases did the participants disagree, and no one strongly disagreed. Therefore, participants rated the experience very positively in all tasks and metrics.

\begin{figure}[t]
    \centering
    \includegraphics[height=6cm]{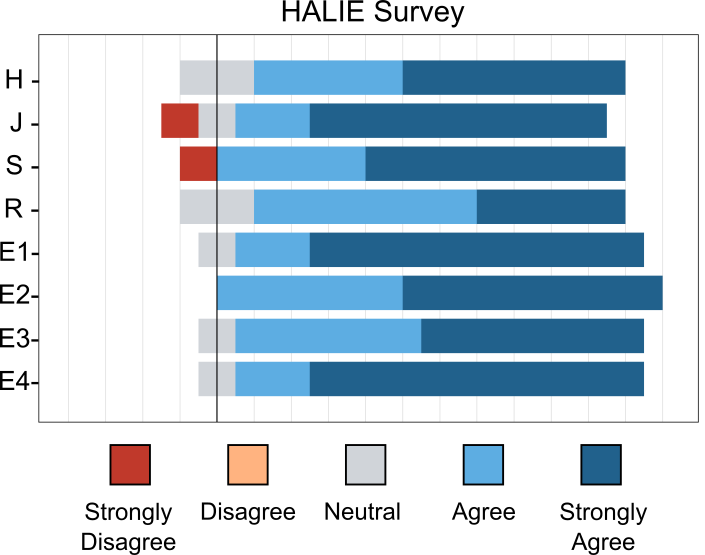}
    \caption{Likert-scale results of the HALIE survey. H: \textit{Helpfulness}, J: \textit{Enjoyment}, S: \textit{Satisfaction}, R: \textit{Responsiveness}, E1: \textit{Ease of Use (EoU) - Interaction and Support}, E2: \textit{EoU - Search}, E3: \textit{EoU - Navigation and Exploration}, E4: \textit{EoU - Controlling Physical Objects}.}
    \label{fig:halie_survey}
\end{figure}

\para{HALIE survey} 
The results of the HAILIE survey also show that the participants responded very positively to the system (\figurename~\ref{fig:halie_survey}). Across all questions,  $89.6\%$ of the responses either agreed ($31.3\%$) or strongly agreed ($58.3\%$) with the questionnaire statements. Only in $2.1\%$ of the cases did the participants strongly disagree. This rate corresponds to one participant for each enjoyment and satisfaction rating.

Users reported that the AI tool helped to find and locate objects in the environment. As P9 described, \textit{“It can easily find objects that could otherwise be ignored”}. P8 stated, \textit{“It helps finding the objects easily”}. P11 pointed out that an additional visual or acoustic cue could help draw attention to the highlighted object when it is not in the field of view. 

One participant (P8) said, \textit{“The interaction becomes smoother with [more] tasks, as with every task, you can understand how to command the AI tool better”}. Some participants mentioned that, over time, they tried to \textit{talk a little bit more slowly and clearly} (P1), as the transcription model (Whisper) sometimes inaccurately transcribed their speech. 

Overall users described the tool as \textit{helpful and interesting} (P1), \textit{accurate, precise and fun} (P7), and \textit{supportive} (P11). 

Most of the comments found the tool useful and easy to operate. As P5 stated, \textit{“it highlights the objects, gives information about specified objects, and also navigates to them”}. Regarding the multi-room search experience, P4 stated to be \textit{“able to visually display whether the items are available, while the traditional method requires you to walk over and confirm in person”}.

\section{Evaluation of object relationships in AR}
\label{sect:object_relationships_ar}

In our second exploratory user study, we specifically investigated the use and visualization of relationship edges in AR. For this purpose, we compare our full \textsc{node+edge} method with a \textsc{node-only} baseline. In this evaluation, the availability of relationship information and its visual representation are considered together, rather than independently.

We used a within-subjects design across two different tasks, which were evaluated separately. Task and condition order were counterbalanced across participants. For Task T2, device order was held constant across participants to ensure procedural consistency and comparability. Consequently, device order was not treated as an experimental factor. We focus on the aspects that are typically most relevant for user interaction~\cite{xu2023xair}, namely object grounding and association.

\subsection{Study setup}

\begin{figure}[t]
\centering
\subfloat[Task 1\label{fig:task_1}]{
    \includegraphics[width=0.47\linewidth]{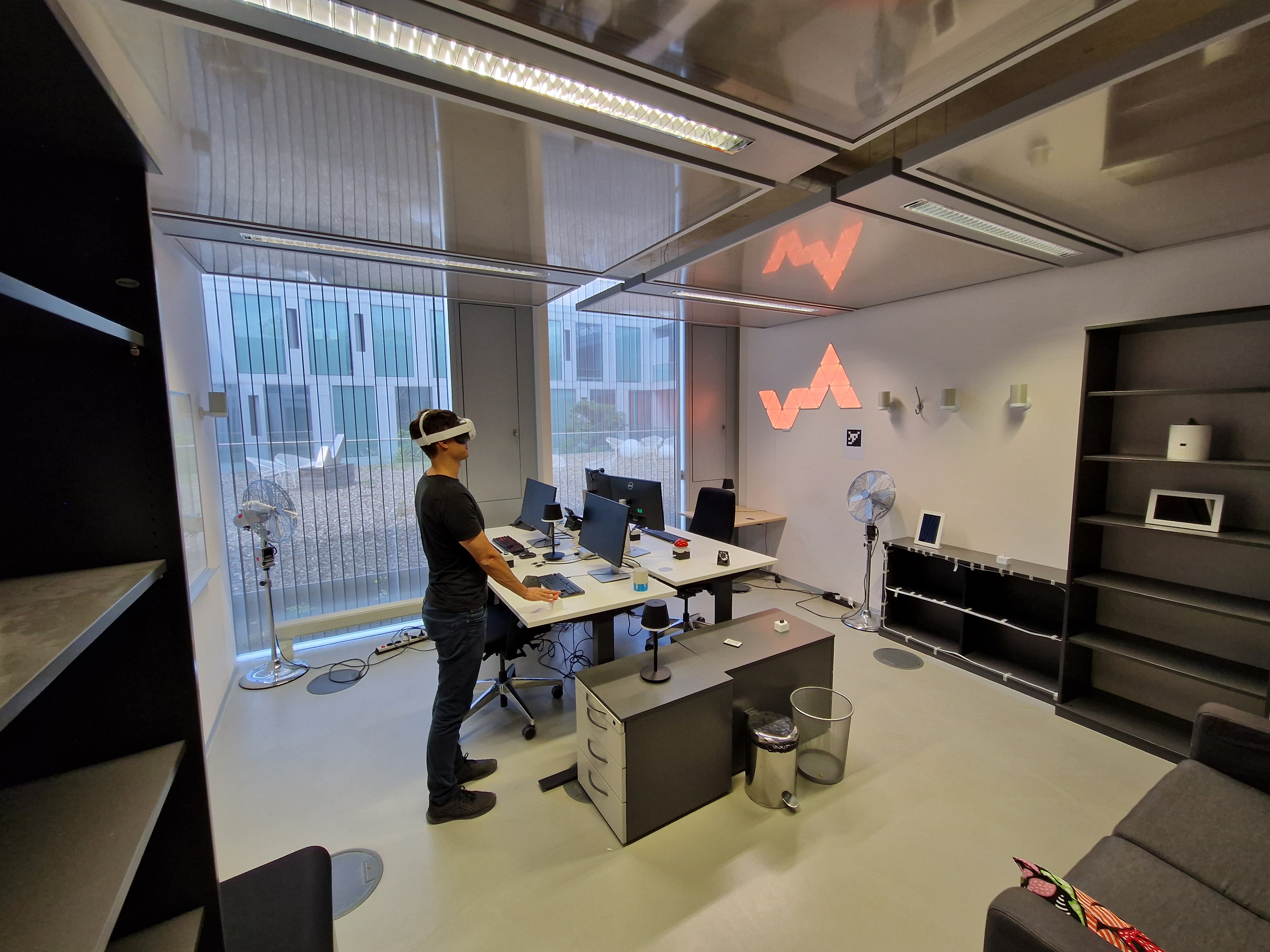}
}
\hfill
\subfloat[Task 2\label{fig:task_2}]{
    \includegraphics[width=0.47\linewidth]{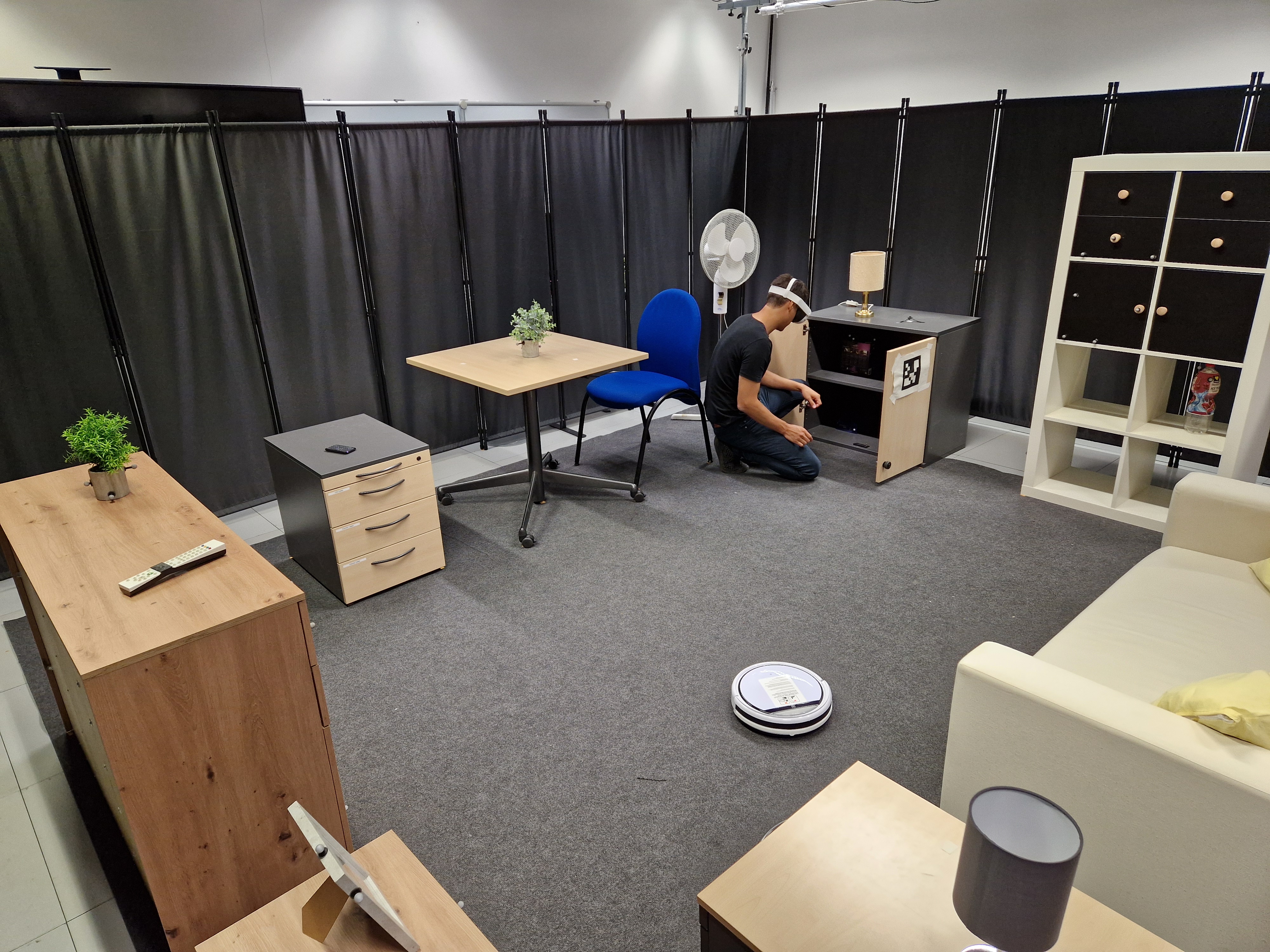}
}
\caption{Object relationships in AR study setup. (a) Task 1: Device-to-device association in an office environment, where users identify associations between input and output devices. (b) Task 2: Object-part association in a living-room-style environment, where users identify parts belonging to an electronic device; some parts are distributed throughout the room and hidden in cabinets and drawers.}
\label{fig:obj_rel_study}
\end{figure}

\para{Design and tasks.} 
We designed the following two tasks to explore the usability of semantic relationships in AR:

(T1) \textit{Device-to-device association:} In this task, participants investigated the relationships between input devices and their corresponding output devices in an IoT automation setup. For example, a button could control multiple output devices, such as a lamp, smart fan, or digital photo frame. The input and output devices were distributed throughout the room. The goal was to understand which output devices were associated with each input device and to observe the resulting state changes during interaction.

Depending on the condition, these input-to-output associations were either visually supported through semantic edges (\textsc{node+edge}) or had to be inferred through scene exploration and device interaction (\textsc{node-only}). In both conditions, participants reported the observed state changes separately for each output device using the interface. Each state change was visible for only two seconds, but could be triggered repeatedly until participants were satisfied with their response. In each condition, participants interacted with five different input devices. The input-to-output associations were balanced across conditions, meaning that each condition included the same distribution of output devices controlled by each input device. This task evaluates whether semantic relationships can support users in understanding device associations and interpreting interaction outcomes.

(T2) \textit{Object-part association:} Participants are given a parent object and asked to identify the corresponding parts that belong to it. For this task, we focused on electronic devices because they provide a suitable number of identifiable parts. For example, a cleaning robot may include multiple parts distributed throughout the environment, such as a remote control, filter, charging station, and charging cable. We also used a mixer as a second electronic device. Both devices consisted of one base object and nine subparts to allow a fair comparison between conditions.

Each electronic device was assigned one condition. All parts were distributed throughout the room, some partially hidden in cabinets and drawers. The participants were allowed to explore the scene and inspect parts, including opening cabinets and drawers. However, they were instructed to keep the parts stationary and not move them around. 
The goal of the task was to determine which physical parts in the environment belonged to the given parent object. Depending on the condition, this association was either visually supported through semantic edges or had to be inferred through scene exploration in the \textsc{node-only} condition. In both conditions, participants indicated their understanding by confirming the corresponding part nodes through the interface. This standardized confirmation step allowed us to compare task completion across conditions while evaluating whether semantic relationships support the identification of object-part associations.

\para{Participants.} For this study, we recruited 16 participants, aged 23--40 years ($\mu = 28.38$, $\sigma = 4.29$). Eleven participants identified as male (68.75\%) and five as female (31.25\%). All participants had a background in computer science. Twelve participants were Asian (75.00\%), three were European (18.75\%), and one was African (6.25\%). Of the 16 participants, 15 reported having prior AR/VR experience (93.75\%), while one had none (6.25\%). Ten participants used an AR headset less than once a month within the last 24 months (62.50\%); two had never used one (12.50\%); two used one to three times a month (12.50\%); one used one to three times a week (6.25\%), and one used an AR headset more than three times a week (6.25\%). In addition, 14 participants reported prior gaming experience (87.50\%), and 11 participants reported familiarity with semantic scene graphs (68.75\%).

\para{Metrics.} To analyze qualitative feedback, we designed a custom questionnaire (SSG survey) for object relationships in AR. The questionnaire consisted of ten items that assessed task support (Q1), learnability (Q2), object relevance (Q3), relationship understanding (Q4), scene and task context (Q5), decision support (Q6), task speed (Q7), task precision and effectiveness (Q8), visual information load (Q9) and overall satisfaction (Q10). This was followed by a five-item preference rating comparing the two conditions, covering perceived task effectiveness, object relevance, relationship understanding, scene and task context understanding, and overall preference. We used the NASA-TLX to assess perceived workload and conducted a semi-structured interview. In addition, we measured the time for each condition. We further measured success and error rates based on whether participants selected the correct or incorrect objects. For this purpose, we used precision, recall, and the F1 score. A true positive (TP) denotes a correctly selected child object, a false positive (FP) denotes an incorrectly selected child object, and a false negative (FN) denotes a relevant child object that was not selected. A full list of the object relationship questionnaire items, preference ratings, and interview questions can be found in the supplementary material.

\para{Procedure.} The study received approval from the university ethics board. Similar to the previous study, participants received an overview of the study and its objectives and were asked to review and sign a consent form to confirm their understanding of the procedure and data collection. We administered a demographic questionnaire. Then, the users completed a short tutorial to become familiar with the AR interface. For each task, we used a different environment. For \textbf{T1}, we used an office environment equipped with 20 IoT devices, such as lamps, digital photo frames, and fans, and 10 input devices, such as buttons and remote controls. These input and output devices were distributed throughout the room, and one input device could control multiple output devices. For \textbf{T2}, we used a living room environment with two different electronic devices, one for each condition: a cleaning robot and an electronic mixer. Both consisted of ten objects in total to ensure a fair comparison between the conditions. Full lists of the IoT devices, input devices, and object parts are provided in the supplementary material.

\subsection{Results}
We conducted t-tests to evaluate the differences between \textsc{node+edge} and \textsc{node-only} on the completion times for each task separately. In addition to the p-values, we also report the effect size using Cohen's $d$. For NASA TLX results, success and error rates, and SSG survey questions, we used Wilcoxon signed-rank tests and report the effect size using the rank-biserial correlation.

\para{Task completion time.}
We observed significant differences between \textsc{node+edge} and \textsc{node-only} for both tasks.
For T1 (device to device association), \textsc{node+edge} ($\mu=808$ s, $\sigma=136$ s) resulted in a significantly ($p=0.013, d=0.70$) lower task completion time than \textsc{node-only} ($\mu=996$ s, $\sigma=243$ s). 
For T2 (object-part association), \textsc{node+edge} ($\mu=215$ s, $\sigma=85.3$ s) also resulted in significantly ($p=0.001, d=0.97$) lower task completion time than \textsc{node-only} ($\mu=369$ s, $\sigma=143.8$ s).

\para{Perceived Task load.}
Regarding the ratings obtained from the NASA TLX, we observed significant differences between \textsc{node+edge} and \textsc{node-only} for all subscores in both tasks. Specifically, \textsc{node+edge} resulted in significantly lower scores than \textsc{node-only} for mental demand (T1: $p<0.001, r=0.96$, T2: $p=0.002, r=1.0$), physical demand (T1: $p=0.002, r=0.94$, T2: $p=0.004, r=1.0$), temporal demand (T1: $p=0.009, r=1.0$, T2: $p=0.003, r=1.0$), effort (T1: $p=0.001, r=1.0$, T2: $p<0.001, r=0.98$), and frustration (T1: $p=0.003, r=0.97$, T2: $p=0.002, r=1.0$). Regarding performance, \textsc{node+edge} resulted in a significantly higher score than \textsc{node-only} (T1: $p=0.002, r=0.89$, T2: $p<0.001, r=1.0$), with the performance score being inverted from the original NASA TLX questionnaires, so a high score aligns with good performance.

\begin{table}[!t]
    \centering
    \scriptsize
    \caption{Mean $\mu$ and standard deviation $\sigma$ of the subscales of the NASA TLX questionnaire in the evaluation of object relationships.}
    \resizebox{\columnwidth}{!}{%
    \begin{tabular}{c|cc|cc}
         & \multicolumn{2}{c|}{Task 1} & \multicolumn{2}{c}{Task 2} \\
         \hline
         & \textsc{node+edge} &  \textsc{node-only} & \textsc{node+edge} & \textsc{node-only}\\
         \hline
         \multirow{2}{*}[-1pt]{\makecell[c]{Mental\\Demand}}
         & $\mu=23.8$ & $\mu=58.8$ & $\mu=16.3$ & $\mu=51.9$ \\
         & $\sigma=13.6$ & $\sigma=24.7$ & $\sigma=12.0$ & $\sigma=27.6$ \\
         \hline
         \multirow{2}{*}[-1pt]{\makecell[c]{Physical\\Demand}}
         & $\mu=30.0$ & $\mu=56.9$ & $\mu=19.4$ & $\mu=54.4$ \\
                        & $\sigma=18.6$ & $\sigma=30.3$ & $\sigma=16.9$ & $\sigma=34.6$ \\
         \hline
         \multirow{2}{*}[-1pt]{\makecell[c]{Temporal\\Demand}}
         & $\mu=19.4$ & $\mu=40.0$ & $\mu=15.0$ & $\mu=36.9$ \\
                        & $\sigma=14.4$ & $\sigma=28.0$ & $\sigma=14.6$ & $\sigma=26.8$ \\
         \hline
         \multirow{2}{*}{Effort}
         & $\mu=28.1$ & $\mu=70.0$ & $\mu=20.6$ & $\mu=60.6$ \\
                & $\sigma=18.3$ & $\sigma=23.4$ & $\sigma=18.4$ & $\sigma=27.7$ \\
         \hline
         \multirow{2}{*}{Frustration}
         & $\mu=13.8$ & $\mu=40.0$ & $\mu=8.75$ & $\mu=41.25$ \\
                    & $\sigma=10.2$ & $\sigma=28.5$ & $\sigma=8.06$ & $\sigma=27.54$ \\
         \hline
         \multirow{2}{*}{Performance}
         & $\mu=87.5$ & $\mu=55.0$ & $\mu=94.4$ & $\mu=60.0$ \\
                    & $\sigma=10.6$ & $\sigma=26.8$ & $\sigma=7.27$ & $\sigma=25.94$ \\
        \hline
    \end{tabular}}
    \label{tab:mean-sd-object-relations}
\end{table}

\begin{table}[!t]
    \centering
    \scriptsize
    \caption{Mean $\mu$ and standard deviation $\sigma$ of the success and error rates in the evaluation of object relationships.}
    \begin{tabular}{c|cc|cc}
         & \multicolumn{2}{c|}{Task 1} & \multicolumn{2}{c}{Task 2} \\
         \hline
         & \textsc{node+edge} &  \textsc{node-only} & \textsc{node+edge} & \textsc{node-only}\\
        \hline
        \multirow{2}{*}{Recall}
        & $\mu=0.99$ & $\mu=0.74$ & $\mu=0.99$ & $\mu=0.75$ \\
                & $\sigma=0.02$ & $\sigma=0.14$ & $\sigma=0.03$ & $\sigma=0.16$ \\
        \hline
        \multirow{2}{*}{Precision}
        & $\mu=0.99$ & $\mu=0.98$ & $\mu=1.0$ & $\mu=0.89$ \\
                & $\sigma=0.02$ & $\sigma=0.03$ & $\sigma=0.0$ & $\sigma=0.19$ \\
        \hline
        \multirow{2}{*}{f1}
         & $\mu=0.99$ & $\mu=0.84$ & $\mu=1.0$ & $\mu=0.8$ \\
            & $\sigma=0.02$ & $\sigma=0.10$ & $\sigma=0.01$ & $\sigma=0.14$ \\
        \hline
    \end{tabular}
    \label{tab:mean-sd-object-relations}
\end{table}

\para{Success and error rates.}
Regarding the performance, we observed a significant main effect on recall, and F1 for both tasks.
Specifically, recall (T1: $p<0.001, r=1.0$, T2: $p<0.001, r=1.0$) and F1 (T1: $p<0.001, r=1.0$, T2: $p<0.001, r=1.0$) were significantly higher for \textsc{node+edge} than for \textsc{node-only}. For T2 (object-part association), precision was also significantly higher for \textsc{node+edge} compared to \textsc{node-only} ($p=0.036, r=1.0$), while, for T1 (device to device association), we could not observe a significant difference ($p=0.1, r=1.0$).

\para{Other questions.}
For the additional questions, we found significant differences between \textsc{node+edge} and \textsc{node-only} for all ten questions under both conditions. More specifically, the scores for \textsc{node+edge} were significantly higher than the corresponding scores for \textsc{node-only} for all questions (Q1--Q10). The corresponding p-values can be found in \tablename~\ref{tab:mean-sd-object-relations}. Regarding the preference questionnaire, all participants preferred the node-edge condition in all questions.

\subsection{Semi-structured interview}

\para{Object relationships support semantic association understanding}.
Participants repeatedly stated that edges helped them "see" the relationships between different devices in task 1, as well as between parts and their parent objects in task 2. This reduced the need to infer relationships from object labels, state analysis, or trial and error. Moreover, P14 stated that, without edges, participants may overlook relevant objects or misinterpret relationships among objects. Most of the participants reported that, without explicit relationship cues, they had to manually identify child nodes by inspecting individual objects, searching through all nodes, or moving around the room to locate relevant objects. Participants described the comparison between the tasks as follows: Edges were useful in both tasks, but solved different problems. In the IoT scenario, edges helped users identify input-output relationships more quickly and reliably, reducing the risk of overlooking affected devices. In the household object-part scenario, they helped users identify semantic or part-whole relationships that were not obvious from labels or visual appearance alone.

\begin{table}[!t]
    \centering
    \scriptsize
    \caption{Mean $\mu$ and standard deviation $\sigma$ of the responses to the remaining questions evaluating object relationships for \textsc{node+edge} and \textsc{node-only}, reported separately for Task 1 and Task 2. The third line in each row reports the statistical results from the Wilcoxon test including the rank-biserial correlation $r$}.
    \begin{tabular}{c|cc|cc}
         & \multicolumn{2}{c|}{Task 1} & \multicolumn{2}{c}{Task 2} \\
         \hline
         & \textsc{node+edge} &  \textsc{node-only} & \textsc{node+edge} & \textsc{node-only}\\
        \hline
        \multirow{3}{*}{Q1}
        & $\mu=4.75$ & $\mu=3.13$ & $\mu=4.81$ & $\mu=3.56$ \\
            & $\sigma=0.45$ & $\sigma=1.03$ & $\sigma=0.40$ & $\sigma=0.89$ \\
            & \multicolumn{2}{c|}{$p<0.001, r=1.0$} & \multicolumn{2}{c}{$p=0.001, r=1.0$}\\
        \hline
        \multirow{3}{*}{Q2}
        & $\mu=4.63$ & $\mu=3.56$ & $\mu=4.75$ & $\mu=3.75$ \\
            & $\sigma=0.5$ & $\sigma=1.09$ & $\sigma=0.45$ & $\sigma=1.07$ \\
            & \multicolumn{2}{c|}{$p=0.005, r=1.0$} & \multicolumn{2}{c}{$p=0.006, r=0.89$}\\
        \hline
        \multirow{3}{*}{Q3}
        & $\mu=4.69$ & $\mu=2.56$ & $\mu=4.69$ & $\mu=2.56$ \\
            & $\sigma=0.48$ & $\sigma=1.03$ & $\sigma=0.79$ & $\sigma=1.32$ \\
            & \multicolumn{2}{c|}{$p<0.001, r=1.0$} & \multicolumn{2}{c}{$p<0.001, r=1.0$}\\
        \hline
        \multirow{3}{*}{Q4}
        & $\mu=4.69$ & $\mu=2.19$ & $\mu=4.44$ & $\mu=2.19$ \\
            & $\sigma=0.48$ & $\sigma=1.11$ & $\sigma=0.73$ & $\sigma=0.98$ \\
            & \multicolumn{2}{c|}{$p<0.001, r=1.0$} & \multicolumn{2}{c}{$p<0.001, r=1.0$}\\
        \hline
        \multirow{3}{*}{Q5}
        & $\mu=4.31$ & $\mu=2.81$ & $\mu=4.38$ & $\mu=3.06$ \\
            & $\sigma=0.60$ & $\sigma=1.33$ & $\sigma=0.62$ & $\sigma=0.85$ \\
            & \multicolumn{2}{c|}{$p=0.00
, r=1.0$} & \multicolumn{2}{c}{$p=0.001, r=1.0$}\\
        \hline
        \multirow{3}{*}{Q6}
        & $\mu=4.5$ & $\mu=2.44$ & $\mu=4.44$ & $\mu=2.5$ \\
            & $\sigma=0.73$ & $\sigma=1.15$ & $\sigma=0.63$ & $\sigma=0.97$ \\
            & \multicolumn{2}{c|}{$p=0.002, r=1.0$} & \multicolumn{2}{c}{$p=0.001, r=0.95$}\\
        \hline
        \multirow{3}{*}{Q7}
        & $\mu=4.63$ & $\mu=2.38$ & $\mu=4.69$ & $\mu=2.63$ \\
            & $\sigma=0.62$ & $\sigma=1.36$ & $\sigma=0.48$ & $\sigma=1.26$ \\
            & \multicolumn{2}{c|}{$p<0.001, r=1.0$} & \multicolumn{2}{c}{$p<0.001, r=1.0$}\\
        \hline
        \multirow{3}{*}{Q8}
        & $\mu=4.81$ & $\mu=2.5$ & $\mu=4.75$ & $\mu=2.63$ \\
            & $\sigma=0.40$ & $\sigma=1.16$ & $\sigma=0.45$ & $\sigma=1.20$ \\
            & \multicolumn{2}{c|}{$p<0.001, r=1.0$} & \multicolumn{2}{c}{$p<0.001, r=1.0$}\\
        \hline
        \multirow{3}{*}{Q9}
        & $\mu=4.06$ & $\mu=3.5$ & $\mu=4.44$ & $\mu=3.38$ \\
            & $\sigma=0.57$ & $\sigma=0.97$ & $\sigma=0.51$ & $\sigma=0.96$ \\
            & \multicolumn{2}{c|}{$p=0.05, r=0.57$} & \multicolumn{2}{c}{$p=0.005, r=1.0$}\\
        \hline
        \multirow{3}{*}{Q10}
        & $\mu=4.5$ & $\mu=2.63$ & $\mu=4.56$ & $\mu=2.88$ \\
            & $\sigma=0.52$ & $\sigma=1.20$ & $\sigma=0.51$ & $\sigma=0.96$ \\
            & \multicolumn{2}{c|}{$p<0.001, r=1.0$} & \multicolumn{2}{c}{$p<0.001, r=1.0$}\\
        \hline
    \end{tabular}
    \label{tab:mean-sd-object-relations}
\end{table}

\para{Visualization of object relationships.} 
Most participants found the visualization clear and acceptable in the tested scenes, especially when edges were filtered to the selected parent object (P1, P3, P7, P9, P10, P12--P16). However, half of the participants warned that showing too many edges, showing all edges at once, or using complex graphs could lead to visual clutter. The participants stated that filtering the edges to the selected parent object made the visualization easier to understand (P1, P3, P9). The participants suggested adapting edge visualization to graph complexity, for example, by adjusting edge thickness when many edges are shown (P13, P16) or by numbering edges when sequence matters (P2). Participants described \textsc{node-only} visualization as useful for identification of static objects, but limited when object interactions or relationships were relevant. While P11 described the information as sparse, P7 noted that labels helped identify objects and understand their names or functions. P14 further stated that labels could help identify hidden objects, such as recognizing a remote control located inside a cabinet without opening it.

\para{Potential application scenarios for object relationships in AR}.
Participants suggested many real-world scenarios in which object relationships could be useful, including smart homes and IoT control (P5, P6, P14, P15), assembling parts and identifying which components belong together (P2, P4, P12, P15, P16), factories and production lines (P8, P11, P14, P15), supermarkets and recipe/product relationships (P9, P12, P14), kitchens involving ingredients, cookware, and recipes (P10, P12, P14), restaurants and storage/preparation workflows (P8), student dorms or small homes with cluttered storage (P1), museums linking artworks, artists, periods, or themes (P16), libraries linking books by topic or author (P14), building navigation and room/office relationships (P3, P14) and facility management involving parts and devices (P14).

\para{Overall user feedback}. The dominant finding in the interviews is that the \textsc{node+edge} representation was preferred because it made relationships visible, reduced search effort, improved speed and confidence, and supported relational scene understanding. These preferences were highlighted by nearly all participants (P1-14, P16). The \textsc{node-only} representation was not useless, but its value was narrower. It helped participants identify objects, read labels, and understand what was present in the scene (P2, P3, P6, P7, P10, P12--P14, P16). Several participants (P3, P9, P10, P13--P16) noted that relationship visualization was useful, but should be filtered or interactively managed to avoid visual clutter. 

\section{Discussion}

\subsection{Design implications}

\para{Situated assistance using an SSG with rich object relationships.}
Our experiments on SSG grounding and both user studies confirm that an SSG is a powerful representation for situated assistance. The SSG is beneficial for tasks that require relational reasoning and for supporting them with task-dependent visualizations.

\para{Authoring of an SSG.}
Our technical evaluation on SSG authoring showed that authoring is effective for improving AR systems using SSG technology. Since state-of-the-art SSG generation methods cannot achieve reasonable accuracy, SSG systems should include a human-in-the-loop authoring layer. This layer should support one-time corrections while also enabling continuous refinement over time, for example, by allowing users to demonstrate input-output mappings during interaction.

\para{Visualization of object relationships.}
Our user study demonstrates that visualizing object relationships can effectively support real-world tasks. However, these visualizations should be task-dependent, filtered, and interactively managed to avoid visual clutter. In particular, visualizing topological relationships (e.g., \textit{on top of}, \textit{inside}, \textit{close to}, \textit{above}) is often unnecessary, as humans can infer them. Such relationships are primarily useful for LLM reasoning tasks, such as object grounding to resolve ambiguity between object instances. In contrast, we observed that visualizing certain semantic relationships, particularly, functional dependencies, can help users better understand associations between objects. Therefore, it is important to distinguish between relationships needed for LLM reasoning and those additionally beneficial for visualization in situated assistance. 

To further reduce visual clutter and support visual scalability in environments with large numbers of objects, we recommend an interactive and context-aware visualization approach, which selectively displays relationships based on user interactions with specific objects or the relevance of nodes and relationships to a given query.

\subsection{Generation and authoring of SSG}
The SSG representation outperformed the na\"ive MLLM approach. While an MLLM excels at analyzing single frames, it struggles to capture the context of an entire 3D scene, where a consistent representation proves to be more effective. Moreover, providing large numbers of images as a context to an MLLM is inefficient, slow, costly, and practically limited by service providers. Furthermore, we show that incorporating edges into the graph supports LLM reasoning: In 3D scenes, multiple object instances often share the same label, and relying solely on an object's label, position, and size is frequently insufficient. In such cases, relationships between objects are essential for distinguishing between instances, a strategy that mirrors how humans describe objects within an environment. 

Together, these findings from our technical evaluation provide initial evidence for our first research question by showing that object relationships can benefit object grounding in AR-relevant tasks.

The quantitative evaluation of SSG authoring showed that authoring in both rooms significantly outperformed the baseline. Although six participants had little to no experience with AR/VR, they were still able to edit the SSG, resulting in significantly better performance than automatic generation alone.

Regarding our second research question, our results show that SSG authoring can improve the quality. This finding is important to all SSG-powered applications, for example, in robotics. We have focused on authoring in AR, although other forms of authoring (e.g., desktop authoring) may be similarly effective.

\subsection{SSG with rich object relationships}
\para{User interface agent}
Through our evaluation of the AR user interface agent, we found that SSG can be effectively used in AR environments. The overall ratings in the study were positive, including qualitative feedback. The results were consistent across all metrics. All tasks were successfully completed by users in a real environment, including those with little or no background in AR/VR. Regarding our second research question, our results show that authoring in AR can improve the quality of an SSG.

\para{Object Relationships in AR}
Through our second user study, we found that most metrics showed that the \textsc{node+edge} condition performed significantly better than the \textsc{node-only} baseline.

For perceived workload, the results showed that \textsc{node+edge} led to significantly lower perceived workload in both tasks and to significantly higher perceived task performance. Similarly, for task completion time, participants required significantly less time to complete both tasks in the \textsc{node+edge} condition.

For task performance, the results showed a significant main effect on recall and F1 score for both tasks. However, for Task 1, there was no significant effect on precision, whereas there was a significant effect for Task 2. We believe this is because once a device was identified in the \textsc{node-only} condition of Task 1, participants could infer the mapping through the observed state change. In contrast, in Task 2, there was greater confusion about which objects belonged together, making precision more dependent on the edge information.
Across all ten items in our SSG survey, participants rated the \textsc{node+edge} condition significantly higher than the \textsc{node-only} baseline. This further supports our finding that visualizing object relationships helped participants complete the tasks.

In summary, the two studies provide complementary evidence for answering our first research question on the role of object relationships in AR interfaces. The first study shows that an SSG-based AR user interface agent can be used effectively in realistic environments, while the second study provides comparative evidence that object relationships can improve human-centric task performance compared to \textsc{node-only} systems. Together, these findings suggest that an SSG supports both practical AR interaction and more effective task performance.

\subsection{Limitations and future work}

We see several technical limitations that should be addressed in future efforts. The pipeline for SSG generation is currently static: The SSG is generated once and can only be manually updated through scene authoring, either after generation or iteratively during interaction. There is no automatic dynamic update of the scene graph through object tracking, change detection, or other related methods. Therefore, future work could investigate dynamic SSG updates that continuously reflect changes in the physical environment. This extension introduces several technical and design challenges, including maintaining consistent object identities under movement and occlusion, detecting relevant interaction events, including when they start and end, updating object relationships, and handling uncertainty or errors in tracking and detection.

We also acknowledge that the participants samples in our studies were rather homogeneous containing relatively young participants of which a majority has a background in computer science. For better generalizability, future work should consider a broader, more diverse participant sample.

Our work focuses on small to medium-sized room-scale environments. Scaling the approach to substantially larger or more complex environments, such as factories, open office floors, or object-dense multi-room settings, remains a limitation, as the number of objects and relationships may make full verification and correction difficult for a single user. Future work should therefore investigate more scalable authoring strategies, such as collaborative editing, prioritizing uncertain graph elements, or semi-automatic correction mechanisms.

Additionally, when interacting with the scene using the LLM approach, the entire SSG is added to the LLM context window. Since context windows have a limited size, the scene graph size is constrained by this limitation. Sometimes, certain queries could not be processed by our system when using the full SSG from the automation pipeline due to token limitations. This limitation needs to be addressed to enable interaction with large scenes or scenes containing extensive and detailed information about objects.

Concerning our user studies, they are merely exploratory at this point and intended to document the capabilities of our approach. Our experiments contain only one comparison, in the second study comparing the guidance interface with and without the semantic relationships. This comparison does not isolate the individual effects of relationship information and its visual representation on user performance. Future work could investigate, for example, the authoring environment (AR vs. desktop) or the relative benefits of LLM reasoning with relationships vs. visualization of relationships. However, finding suitable tasks and baselines to perform such comparisons in a balanced and informative way is not trivial. These challenging questions should be addressed in future studies.

\section{Conclusion}
In this paper, we propose \rg, a novel AR pipeline that uses an SSG to power an intelligent user interface agent. \rg~constructs an SSG with topological and semantic edges. Experiments on diverse benchmarks for open-vocabulary 3D segmentation and 3D object grounding demonstrate that \rg~ outperforms prior approaches. In addition, we introduce a novel AR interface for situated SSG editing. We conducted two user studies: one to evaluate our AR user interface agent, which enables context-aware interactions, and one to evaluate the benefits of object relationships in AR in comparison to a node-only baseline. In the evaluation of the user interface agent, the users confirmed the effectiveness of the system in supporting tasks. We demonstrated this finding across five different prototype applications, including spatial search, navigation, object counting, device control, and multi-room search. The object relationship study showed that AR interfaces incorporating object relationships significantly outperformed the node-only baseline in supporting task completion and task assistance. Participants completed the tasks more effectively with the relationship-aware interface, indicating that object relationships provide meaningful benefits for human-centric AR tasks.

\section*{Acknowledgments} We thank the \textit{International Max Planck Research School for Intelligent Systems} (IMPRS-IS) for supporting Michael Pabst.  This work was supported by the \textit{Alexander von Humboldt Foundation} funded by the German Federal Ministry of Research, Technology and Space, and the German Research Foundation \textit{DFG} (495135767, 390831618).

\bibliographystyle{abbrv-doi}

\bibliography{main}

@inproceedings{gu2024conceptgraphs,
  title={Conceptgraphs: Open-vocabulary 3d scene graphs for perception and planning},
  author={Gu, Qiao and Kuwajerwala, Ali and Morin, Sacha and Jatavallabhula, Krishna Murthy and Sen, Bipasha and Agarwal, Aditya and Rivera, Corban and Paul, William and Ellis, Kirsty and Chellappa, Rama and others},
  booktitle={2024 IEEE International Conference on Robotics and Automation (ICRA)},
  pages={5021--5028},
  year={2024},
  organization={IEEE}
}

@inproceedings{werby2024hierarchical,
  AUTHOR    = {Abdelrhman Werby AND Chenguang Huang AND Martin Büchner AND Abhinav Valada AND Wolfram Burgard}, 
    TITLE     = {{Hierarchical Open-Vocabulary 3D Scene Graphs for Language-Grounded Robot Navigation}}, 
    BOOKTITLE = {Proceedings of Robotics: Science and Systems}, 
    YEAR      = {2024}, 
    ADDRESS   = {Delft, Netherlands}, 
    MONTH     = {July}, 
    DOI       = {10.15607/RSS.2024.XX.077},
}

@article{maggio2024clio,
  author={Maggio, Dominic and Chang, Yun and Hughes, Nathan and Trang, Matthew and Griffith, Dan and Dougherty, Carlyn and Cristofalo, Eric and Schmid, Lukas and Carlone, Luca},
  journal={IEEE Robotics and Automation Letters}, 
  title={Clio: Real-Time Task-Driven Open-Set 3D Scene Graphs}, 
  year={2024},
  volume={9},
  number={10},
  pages={8921-8928},
  doi={10.1109/LRA.2024.3451395}
}

@inproceedings{peng2023openscene,
  author={Peng, Songyou and Genova, Kyle and Jiang, Chiyu and Tagliasacchi, Andrea and Pollefeys, Marc and Funkhouser, Thomas},
  booktitle={2023 IEEE/CVF Conference on Computer Vision and Pattern Recognition (CVPR)}, 
  title={OpenScene: 3D Scene Understanding with Open Vocabularies}, 
  year={2023},
  volume={},
  number={},
  pages={815-824},
  doi={10.1109/CVPR52729.2023.00085},
}

@inproceedings{kerr2023lerf,
  title={Lerf: Language embedded radiance fields},
  author={Kerr, Justin and Kim, Chung Min and Goldberg, Ken and Kanazawa, Angjoo and Tancik, Matthew},
  booktitle={Proceedings of the IEEE/CVF International Conference on Computer Vision},
  pages={19729--19739},
  year={2023}
}

@inproceedings{agrawal2022hololabel,
  title={HoloLabel: Augmented reality user-in-the-loop online annotation tool for as-is building information},
  author={Agrawal, Dhruv and Lobsiger, Janik and Bo, Yi Fei and Kaufmann, V{\'e}ronique and Armeni, Iro},
  booktitle={Proceedings of the 2022 European Conference on Computing in Construction},
  pages={580--589},
  year={2022},
  organization={Universit{\`a} degli Studi di Torino}
}

@inproceedings{yue2017scenectrl,
  title={SceneCtrl: Mixed reality enhancement via efficient scene editing},
  author={Yue, Ya-Ting and Yang, Yong-Liang and Ren, Gang and Wang, Wenping},
  booktitle={Proceedings of the 30th annual ACM symposium on user interface software and technology},
  pages={427--436},
  year={2017}
}

@inproceedings{miksik2015semantic,
  title={The semantic paintbrush: Interactive 3d mapping and recognition in large outdoor spaces},
  author={Miksik, Ondrej and Vineet, Vibhav and Lidegaard, Morten and Prasaath, Ram and Nie{\ss}ner, Matthias and Golodetz, Stuart and Hicks, Stephen L and P{\'e}rez, Patrick and Izadi, Shahram and Torr, Philip HS},
  booktitle={Proceedings of the 33rd Annual ACM Conference on Human Factors in Computing Systems},
  pages={3317--3326},
  year={2015}
}

@article{stanescu2022model,
  title={Model-free authoring by demonstration of assembly instructions in augmented reality},
  author={Stanescu, Ana and Mohr, Peter and Schmalstieg, Dieter and Kalkofen, Denis},
  journal={IEEE Transactions on Visualization and Computer Graphics},
  volume={28},
  number={11},
  pages={3821--3831},
  year={2022},
  publisher={IEEE}
}

@article{gpt4o,
  title={Openai gpt-4o},
  author={OpenAI},
  journal={https://platform.openai.com/docs/models. Online. Accessed: November 2024},
  year={2024}
}

@inproceedings{bozkir2024embedding,
  title={Embedding Large Language Models into Extended Reality: Opportunities and Challenges for Inclusion, Engagement, and Privacy},
  author={Bozkir, Efe and {\"O}zdel, S{\"u}leyman and Lau, Ka Hei Carrie and Wang, Mengdi and Gao, Hong and Kasneci, Enkelejda},
  booktitle={Proceedings of the 6th ACM Conference on Conversational User Interfaces},
  pages={1--7},
  year={2024}
}

@inproceedings{tahara2020retargetable,
  title={Retargetable AR: Context-aware augmented reality in indoor scenes based on 3D scene graph},
  author={Tahara, Tomu and Seno, Takashi and Narita, Gaku and Ishikawa, Tomoya},
  booktitle={2020 IEEE International Symposium on Mixed and Augmented Reality Adjunct (ISMAR-Adjunct)},
  pages={249--255},
  year={2020},
  organization={IEEE}
}

@inproceedings{kirillov2023segment,
  title={Segment anything},
  author={Kirillov, Alexander and Mintun, Eric and Ravi, Nikhila and Mao, Hanzi and Rolland, Chloe and Gustafson, Laura and Xiao, Tete and Whitehead, Spencer and Berg, Alexander C and Lo, Wan-Yen and others},
  booktitle={Proceedings of the IEEE/CVF International Conference on Computer Vision},
  pages={4015--4026},
  year={2023}
}

@article{keshavarzi2020scenegen,
  title={Scenegen: Generative contextual scene augmentation using scene graph priors},
  author={Keshavarzi, Mohammad and Parikh, Aakash and Zhai, Xiyu and Mao, Melody and Caldas, Luisa and Yang, Allen Y},
  journal={arXiv preprint arXiv:2009.12395},
  year={2020}
}

@inproceedings{radford2021learning,
  title={Learning transferable visual models from natural language supervision},
  author={Radford, Alec and Kim, Jong Wook and Hallacy, Chris and Ramesh, Aditya and Goh, Gabriel and Agarwal, Sandhini and Sastry, Girish and Askell, Amanda and Mishkin, Pamela and Clark, Jack and others},
  booktitle={International conference on machine learning},
  pages={8748--8763},
  year={2021},
  organization={PMLR}
}

@article{han2020live,
  title={Live semantic 3d perception for immersive augmented reality},
  author={Han, Lei and Zheng, Tian and Zhu, Yinheng and Xu, Lan and Fang, Lu},
  journal={IEEE transactions on visualization and computer graphics},
  volume={26},
  number={5},
  pages={2012--2022},
  year={2020},
  publisher={IEEE}
}

@inproceedings{cheng2021semanticadapt,
  title={Semanticadapt: Optimization-based adaptation of mixed reality layouts leveraging virtual-physical semantic connections},
  author={Cheng, Yifei and Yan, Yukang and Yi, Xin and Shi, Yuanchun and Lindlbauer, David},
  booktitle={The 34th Annual ACM Symposium on User Interface Software and Technology},
  pages={282--297},
  year={2021}
}

@INPROCEEDINGS{lang2019semantics,
  author={Lang, Yining and Liang, Wei and Yu, Lap-Fai},
  booktitle={2019 IEEE Conference on Virtual Reality and 3D User Interfaces (VR)}, 
  title={Virtual Agent Positioning Driven by Scene Semantics in Mixed Reality}, 
  year={2019},
  volume={},
  number={},
  pages={767-775},
  doi={10.1109/VR.2019.8798018}}

@inproceedings{lindlbauer2019context,
author = {Lindlbauer, David and Feit, Anna Maria and Hilliges, Otmar},
title = {Context-Aware Online Adaptation of Mixed Reality Interfaces},
year = {2019},
isbn = {9781450368162},
publisher = {Association for Computing Machinery},
address = {New York, NY, USA},
url = {https://doi.org/10.1145/3332165.3347945} ,
doi = {10.1145/3332165.3347945},
booktitle = {Proceedings of the 32nd Annual ACM Symposium on User Interface Software and Technology},
pages = {147–160},
numpages = {14},
location = {New Orleans, LA, USA},
series = {UIST '19}
}

@inproceedings{cheng2023interactionadapt,
  title={Interactionadapt: Interaction-driven workspace adaptation for situated virtual reality environments},
  author={Cheng, Yi Fei and Gebhardt, Christoph and Holz, Christian},
  booktitle={Proceedings of the 36th Annual ACM Symposium on User Interface Software and Technology},
  pages={1--14},
  year={2023}
}

@inproceedings{radford2023robust,
  title={Robust speech recognition via large-scale weak supervision},
  author={Radford, Alec and Kim, Jong Wook and Xu, Tao and Brockman, Greg and McLeavey, Christine and Sutskever, Ilya},
  booktitle={International conference on machine learning},
  pages={28492--28518},
  year={2023},
  organization={PMLR}
}

@inproceedings{kari2023scene,
  title={Scene Responsiveness for Visuotactile Illusions in Mixed Reality},
  author={Kari, Mohamed and Sch{\"u}tte, Reinhard and Sodhi, Raj},
  booktitle={Proceedings of the 36th Annual ACM Symposium on User Interface Software and Technology},
  pages={1--15},
  year={2023}
}

@inproceedings{dogan2024augmented,
  title={Augmented object intelligence with xr-objects},
  author={Dogan, Mustafa Doga and Gonzalez, Eric J and Ahuja, Karan and Du, Ruofei and Cola{\c{c}}o, Andrea and Lee, Johnny and Gonzalez-Franco, Mar and Kim, David},
  booktitle={Proceedings of the 37th Annual ACM Symposium on User Interface Software and Technology},
  pages={1--15},
  year={2024}
}

@inproceedings{srinidhi2024xair,
  title={XaiR: An XR Platform that Integrates Large Language Models with the Physical World},
  author={Srinidhi, Sruti and Lu, Edward and Rowe, Anthony},
  booktitle={2024 IEEE International Symposium on Mixed and Augmented Reality (ISMAR)},
  pages={759--767},
  year={2024},
  organization={IEEE}
}

@inproceedings{shi2025caring,
  title={CARING-AI: Towards Authoring Context-aware Augmented Reality INstruction through Generative Artificial Intelligence},
  author={Shi, Jingyu and Jain, Rahul and Chi, Seunggeun and Doh, Hyungjun and Chi, Hyung-gun and Quinn, Alexander J and Ramani, Karthik},
  booktitle={Proceedings of the 2025 CHI Conference on Human Factors in Computing Systems},
  pages={1--23},
  year={2025}
}

@article{touvron2023llama,
  title={Llama: Open and efficient foundation language models},
  author={Touvron, Hugo and Lavril, Thibaut and Izacard, Gautier and Martinet, Xavier and Lachaux, Marie-Anne and Lacroix, Timoth{\'e}e and Rozi{\`e}re, Baptiste and Goyal, Naman and Hambro, Eric and Azhar, Faisal and others},
  journal={arXiv preprint arXiv:2302.13971}    ,
  year={2023}
}

@article{zhang2024ferret,
  title={Ferret-v2: An Improved Baseline for Referring and Grounding with Large Language Models},
  author={Zhang, Haotian and You, Haoxuan and Dufter, Philipp and Zhang, Bowen and Chen, Chen and Chen, Hong-You and Fu, Tsu-Jui and Wang, William Yang and Chang, Shih-Fu and Gan, Zhe and others},
  journal={arXiv preprint arXiv:2404.07973}   ,
  year={2024}
}

@article{reid2024gemini,
  title={Gemini 1.5: Unlocking multimodal understanding across millions of tokens of context},
  author={Reid, Machel and Savinov, Nikolay and Teplyashin, Denis and Lepikhin, Dmitry and Lillicrap, Timothy and Alayrac, Jean-baptiste and Soricut, Radu and Lazaridou, Angeliki and Firat, Orhan and Schrittwieser, Julian and others},
  journal={arXiv preprint arXiv:2403.05530}   ,
  year={2024}
}

@inproceedings{yang2025thinking,
  title={Thinking in space: How multimodal large language models see, remember, and recall spaces},
  author={Yang, Jihan and Yang, Shusheng and Gupta, Anjali W and Han, Rilyn and Fei-Fei, Li and Xie, Saining},
  booktitle={2025 IEEE/CVF Conference on Computer Vision and Pattern Recognition (CVPR)},
  pages={10632--10643},
  year={2025},
  organization={IEEE}
}

@inproceedings{xu2023xair,
  title={Xair: A framework of explainable ai in augmented reality},
  author={Xu, Xuhai and Yu, Anna and Jonker, Tanya R and Todi, Kashyap and Lu, Feiyu and Qian, Xun and Evangelista Belo, Jo{\~a}o Marcelo and Wang, Tianyi and Li, Michelle and Mun, Aran and others},
  booktitle={Proceedings of the 2023 CHI Conference on Human Factors in Computing Systems},
  pages={1--30},
  year={2023}
}

@article{
lee2023evaluating,
title={Evaluating Human-Language Model Interaction},
author={Mina Lee and Megha Srivastava and Amelia Hardy and John Thickstun and Esin Durmus and Ashwin Paranjape and Ines Gerard-Ursin and Xiang Lisa Li and Faisal Ladhak and Frieda Rong and Rose E Wang and Minae Kwon and Joon Sung Park and Hancheng Cao and Tony Lee and Rishi Bommasani and Michael S. Bernstein and Percy Liang},
journal={Transactions on Machine Learning Research},
issn={2835-8856},
year={2023},
url={https://openreview.net/forum?id=hjDYJUn9l1},
note={}
}

@article{chen2025llmer,
  title={Llmer: Crafting interactive extended reality worlds with json data generated by large language models},
  author={Chen, Jiangong and Wu, Xiaoyi and Lan, Tian and Li, Bin},
  journal={IEEE transactions on visualization and computer graphics},
  volume={31},
  number={5},
  pages={2715--2724},
  year={2025},
  publisher={IEEE}
}

@article{santarnecchi2025minevra,
  title={Minevra: Exploring the role of generative ai-driven content development in xr environments through a context-aware approach},
  author={Santarnecchi, Emiliano and Balloni, Emanuele and Paolanti, Marina and Frontoni, Emanuele and Stacchio, Lorenzo and Zingaretti, Primo and Pierdicca, Roberto},
  journal={IEEE transactions on visualization and computer graphics},
  volume={31},
  number={5},
  pages={3602--3612},
  year={2025},
  publisher={IEEE}
}

@inproceedings{cheng2024yolo,
  title={Yolo-world: Real-time open-vocabulary object detection},
  author={Cheng, Tianheng and Song, Lin and Ge, Yixiao and Liu, Wenyu and Wang, Xinggang and Shan, Ying},
  booktitle={2024 IEEE/CVF Conference on Computer Vision and Pattern Recognition (CVPR)},
  pages={16901--16911},
  year={2024},
  organization={IEEE}
}

@article{lacoche2025comparative,
  title={Comparative Analysis of AR, VR, and Desktop Tools for Prototyping Augmented Reality Services},
  author={Lacoche, J{\'e}r{\'e}my and Foulonneau, Anthony and Picard, St{\'e}phane Louis Dit},
  journal={IEEE Transactions on Visualization and Computer Graphics},
  year={2025},
  publisher={IEEE}
}

@inproceedings{li2024llm,
  title={LLM-enhanced Scene Graph Learning for Household Rearrangement},
  author={Li, Wenhao and Yu, Zhiyuan and She, Qijin and Yu, Zhinan and Lan, Yuqing and Zhu, Chenyang and Hu, Ruizhen and Xu, Kai},
  booktitle={SIGGRAPH Asia 2024 Conference Papers},
  pages={1--11},
  year={2024}
}

@inproceedings{Milgram1995,
author = {Paul Milgram and Haruo Takemura and Akira Utsumi and Fumio Kishino},
title = {{Augmented reality: a class of displays on the reality-virtuality continuum}},
volume = {2351},
booktitle = {Telemanipulator and Telepresence Technologies},
editor = {Hari Das},
organization = {International Society for Optics and Photonics},
publisher = {SPIE},
pages = {282 -- 292},
year = {1995},
doi = {10.1117/12.197321},
URL = {https://doi.org/10.1117/12.197321}
}

@ARTICLE{Kim2020,
  author={Kim, Ue-Hwan and Park, Jin-Man and Song, Taek-jin and Kim, Jong-Hwan},
  journal={IEEE Transactions on Cybernetics}, 
  title={3-D Scene Graph: A Sparse and Semantic Representation of Physical Environments for Intelligent Agents}, 
  year={2020},
  volume={50},
  number={12},
  pages={4921-4933},
  doi={10.1109/TCYB.2019.2931042}
}

@inproceedings{Wei2022,
author = {Wei, Jason and Wang, Xuezhi and Schuurmans, Dale and Bosma, Maarten and Ichter, Brian and Xia, Fei and Chi, Ed H. and Le, Quoc V. and Zhou, Denny},
title = {Chain-of-thought prompting elicits reasoning in large language models},
year = {2022},
booktitle = {Proceedings of the 36th International Conference on Neural Information Processing Systems},
articleno = {1800},
location = {New Orleans, LA, USA},
}

@inproceedings{Stoakley1995,
author = {Stoakley, Richard and Conway, Matthew J. and Pausch, Randy},
title = {Virtual reality on a WIM: interactive worlds in miniature},
year = {1995},
isbn = {0201847051},
publisher = {ACM Press/Addison-Wesley Publishing Co.},
address = {USA},
url = {https://doi.org/10.1145/223904.223938},
doi = {10.1145/223904.223938},
booktitle = {Proceedings of the SIGCHI Conference on Human Factors in Computing Systems},
pages = {265–272},
numpages = {8},
location = {Denver, Colorado, USA},
series = {CHI '95}
}

@INPROCEEDINGS{Scanqa,
  author={Azuma, Daichi and Miyanishi, Taiki and Kurita, Shuhei and Kawanabe, Motoaki},
  booktitle={2022 IEEE/CVF Conference on Computer Vision and Pattern Recognition (CVPR)}, 
  title={ScanQA: 3D Question Answering for Spatial Scene Understanding}, 
  year={2022},
  volume={},
  number={},
  pages={19107-19117},
  doi={10.1109/CVPR52688.2022.01854}}

@article{deng2024opengraph,
  title={Opengraph: Open-vocabulary hierarchical 3d graph representation in large-scale outdoor environments},
  author={Deng, Yinan and Wang, Jiahui and Zhao, Jingyu and Tian, Xinyu and Chen, Guangyan and Yang, Yi and Yue, Yufeng},
  journal={IEEE Robotics and Automation Letters},
  year={2024},
  publisher={IEEE}
}

@inproceedings{chen2025enhancing,
  title={Enhancing function-calling capabilities in LLMs: Strategies for prompt formats, data integration, and multilingual translation},
  author={Chen, Yi-Chang and Hsu, Po-Chun and Hsu, Chan-Jan and Shiu, Da-shan},
  booktitle={Proceedings of the 2025 Conference of the Nations of the Americas Chapter of the Association for Computational Linguistics: Human Language Technologies (Volume 3: Industry Track)},
  pages={99--111},
  year={2025}
}

@inproceedings{yao2023react,
  title={React: Synergizing reasoning and acting in language models},
  author={Yao, Shunyu and Zhao, Jeffrey and Yu, Dian and Du, Nan and Shafran, Izhak and Narasimhan, Karthik and Cao, Yuan},
  booktitle={International Conference on Learning Representations (ICLR)},
  year={2023}
}

@article{hong20233d,
  title={3d-llm: Injecting the 3d world into large language models},
  author={Hong, Yining and Zhen, Haoyu and Chen, Peihao and Zheng, Shuhong and Du, Yilun and Chen, Zhenfang and Gan, Chuang},
  journal={Advances in Neural Information Processing Systems},
  volume={36},
  pages={20482--20494},
  year={2023}
}

@article{jatavallabhula2023conceptfusion,
  author    = {Jatavallabhula, {Krishna Murthy} and Kuwajerwala, Alihusein and Gu, Qiao and Omama, Mohd and Chen, Tao and Li, Shuang and Iyer, Ganesh and Saryazdi, Soroush and Keetha, Nikhil and Tewari, Ayush and Tenenbaum, {Joshua B.} and {de Melo}, {Celso Miguel} and Krishna, Madhava and Paull, Liam and Shkurti, Florian and Torralba, Antonio},
  title     = {ConceptFusion: Open-set Multimodal 3D Mapping},
  journal   = {Robotics: Science and Systems (RSS)},
  year      = {2023},
}

@inproceedings{linok2025beyond,
  title={Beyond bare queries: Open-vocabulary object grounding with 3d scene graph},
  author={Linok, Sergey and Zemskova, Tatiana and Ladanova, Svetlana and Titkov, Roman and Yudin, Dmitry and Monastyrny, Maxim and Valenkov, Aleksei},
  booktitle={2025 IEEE International Conference on Robotics and Automation (ICRA)},
  pages={13582--13589},
  year={2025},
  organization={IEEE}
}

@inproceedings{yamazaki2024open,
  title={Open-fusion: Real-time open-vocabulary 3d mapping and queryable scene representation},
  author={Yamazaki, Kashu and Hanyu, Taisei and Vo, Khoa and Pham, Thang and Tran, Minh and Doretto, Gianfranco and Nguyen, Anh and Le, Ngan},
  booktitle={2024 IEEE International Conference on Robotics and Automation (ICRA)},
  pages={9411--9417},
  year={2024},
  organization={IEEE}
}

@inproceedings{koch2024open3dsg,
  title={Open3dsg: Open-vocabulary 3d scene graphs from point clouds with queryable objects and open-set relationships},
  author={Koch, Sebastian and Vaskevicius, Narunas and Colosi, Mirco and Hermosilla, Pedro and Ropinski, Timo},
  booktitle={Proceedings of the IEEE/CVF Conference on Computer Vision and Pattern Recognition},
  pages={14183--14193},
  year={2024}
}

@inproceedings{dong2023maskclip,
  title={Maskclip: Masked self-distillation advances contrastive language-image pretraining},
  author={Dong, Xiaoyi and Bao, Jianmin and Zheng, Yinglin and Zhang, Ting and Chen, Dongdong and Yang, Hao and Zeng, Ming and Zhang, Weiming and Yuan, Lu and Chen, Dong and others},
  booktitle={Proceedings of the IEEE/CVF conference on computer vision and pattern recognition},
  pages={10995--11005},
  year={2023}
}

@inproceedings{cheng2022masked,
  title={Masked-attention mask transformer for universal image segmentation},
  author={Cheng, Bowen and Misra, Ishan and Schwing, Alexander G and Kirillov, Alexander and Girdhar, Rohit},
  booktitle={Proceedings of the IEEE/CVF conference on computer vision and pattern recognition},
  pages={1290--1299},
  year={2022}
}

@article{pabst2025mrunion,
  title={MRUnion: Asymmetric Task-Aware 3D Mutual Scene Generation of Dissimilar Spaces for Mixed Reality Telepresence},
  author={Pabst, Michael and Rudolph, Linda and Brasch, Nikolas and Biener, Verena and Eghtebas, Chloe and Eck, Ulrich and Schmalstieg, Dieter and Klinker, Gudrun},
  journal={IEEE Transactions on Visualization and Computer Graphics},
  year={2025},
  publisher={IEEE}
}

@inproceedings{yang2024llm,
  title={Llm-grounder: Open-vocabulary 3d visual grounding with large language model as an agent},
  author={Yang, Jianing and Chen, Xuweiyi and Qian, Shengyi and Madaan, Nikhil and Iyengar, Madhavan and Fouhey, David F and Chai, Joyce},
  booktitle={2024 IEEE International Conference on Robotics and Automation (ICRA)},
  pages={7694--7701},
  year={2024},
  organization={IEEE}
}

@article{straub2019replica,
  title={The replica dataset: A digital replica of indoor spaces},
  author={Straub, Julian and Whelan, Thomas and Ma, Lingni and Chen, Yufan and Wijmans, Erik and Green, Simon and Engel, Jakob J and Mur-Artal, Raul and Ren, Carl and Verma, Shobhit and others},
  journal={arXiv preprint arXiv:1906.05797},
  year={2019}
}

@inproceedings{achlioptas2020referit3d,
  title={Referit3d: Neural listeners for fine-grained 3d object identification in real-world scenes},
  author={Achlioptas, Panos and Abdelreheem, Ahmed and Xia, Fei and Elhoseiny, Mohamed and Guibas, Leonidas},
  booktitle={European conference on computer vision},
  pages={422--440},
  year={2020},
  organization={Springer}
}

@inproceedings{chen2020scanrefer,
  title={Scanrefer: 3d object localization in rgb-d scans using natural language},
  author={Chen, Dave Zhenyu and Chang, Angel X and Nie{\ss}ner, Matthias},
  booktitle={European conference on computer vision},
  pages={202--221},
  year={2020},
  organization={Springer}
}

@inproceedings{zhang2025open,
  title={Open-vocabulary functional 3d scene graphs for real-world indoor spaces},
  author={Zhang, Chenyangguang and Delitzas, Alexandros and Wang, Fangjinhua and Zhang, Ruida and Ji, Xiangyang and Pollefeys, Marc and Engelmann, Francis},
  booktitle={Proceedings of the Computer Vision and Pattern Recognition Conference},
  pages={19401--19413},
  year={2025}
}

@INPROCEEDINGS{DBSCAN,
  author = {Martin Ester and Hans-Peter Kriegel and J{\"o}rg Sander and Xiaowei Xu},
  title = {A Density-Based Algorithm for Discovering Clusters in Large Spatial Databases with Noise},
  booktitle = {Proc. 2nd Int. Conf. on Knowledge Discovery and Data Mining (KDD-96)},
  year = {1996},
  pages = {226--231}
}

@inproceedings{armeni20193d,
  title={3d scene graph: A structure for unified semantics, 3d space, and camera},
  author={Armeni, Iro and He, Zhi-Yang and Gwak, JunYoung and Zamir, Amir R and Fischer, Martin and Malik, Jitendra and Savarese, Silvio},
  booktitle={Proceedings of the IEEE/CVF international conference on computer vision},
  pages={5664--5673},
  year={2019}
}

@inproceedings{tang2025llm,
  title={LLM Integration in Extended Reality: A Comprehensive Review of Current Trends, Challenges, and Future Perspectives},
  author={Tang, Yiliu and Situ, Jason and Cui, Andrea Yaoyun and Wu, Mengke and Huang, Yun},
  booktitle={Proceedings of the 2025 CHI Conference on Human Factors in Computing Systems},
  pages={1--24},
  year={2025}
}

@inproceedings{rotondi2025fungraph,
  title={Fungraph: Functionality aware 3d scene graphs for language-prompted scene interaction},
  author={Rotondi, Dennis and Scaparro, Fabio and Blum, Hermann and Arras, Kai O},
  booktitle={2025 IEEE/RSJ International Conference on Intelligent Robots and Systems (IROS)},
  pages={4083--4090},
  year={2025},
  organization={IEEE}
}

@INPROCEEDINGS{hughes2022hydra, 
    AUTHOR    = {Nathan Hughes AND Yun Chang AND Luca Carlone}, 
    TITLE     = {{Hydra: A Real-time Spatial Perception System for 3D Scene Graph Construction and Optimization}}, 
    BOOKTITLE = {Robotics: Science and Systems (RSS)}, 
    YEAR      = {2022}, 
}

@INPROCEEDINGS{rosinol20203d, 
    AUTHOR    = {Antoni Rosinol AND Arjun Gupta AND Marcus Abate AND Jingnan Shi AND Luca Carlone}, 
    TITLE     = {{3D Dynamic Scene Graphs: Actionable Spatial Perception with Places, Objects, and Humans}}, 
    BOOKTITLE = {Robotics: Science and Systems (RSS)}, 
    YEAR      = {2020}, 
}

@inproceedings{wang2023vl,
  title={Vl-sat: Visual-linguistic semantics assisted training for 3d semantic scene graph prediction in point cloud},
  author={Wang, Ziqin and Cheng, Bowen and Zhao, Lichen and Xu, Dong and Tang, Yang and Sheng, Lu},
  booktitle={Proceedings of the IEEE/CVF conference on computer vision and pattern recognition},
  pages={21560--21569},
  year={2023}
}

@article{heo2026object,
  title={Object-centric representation learning for enhanced 3d semantic scene graph prediction},
  author={Heo, KunHo and Kim, GiHyun and Kim, SuYeon and Cho, MyeongAh},
  journal={Advances in Neural Information Processing Systems},
  volume={38},
  pages={66654--66685},
  year={2026}
}

@inproceedings{
rana2023sayplan,
title={SayPlan: Grounding Large Language Models using 3D Scene Graphs for Scalable Robot Task Planning},
author={Krishan Rana and Jesse Haviland and Sourav Garg and Jad Abou-Chakra and Ian Reid and Niko Suenderhauf},
booktitle={7th Annual Conference on Robot Learning},
year={2023},
url={https://openreview.net/forum?id=wMpOMO0Ss7a}
}

@inproceedings{xu2024multimodal,
  title={Multimodal 3D Fusion and In-Situ Learning for Spatially Aware AI},
  author={Xu, Chengyuan and Kumaran, Radha and Stier, Noah and Yu, Kangyou and H{\"o}llerer, Tobias},
  booktitle={2024 IEEE International Symposium on Mixed and Augmented Reality (ISMAR)},
  pages={485--494},
  year={2024},
  organization={IEEE}
}

@inproceedings{li2024situationadapt,
  title={Situationadapt: Contextual ui optimization in mixed reality with situation awareness via llm reasoning},
  author={Li, Zhipeng and Gebhardt, Christoph and Inglin, Yves and Steck, Nicolas and Streli, Paul and Holz, Christian},
  booktitle={Proceedings of the 37th Annual ACM Symposium on User Interface Software and Technology},
  pages={1--13},
  year={2024}
}

@inproceedings{yang2025mrpilot,
  title={MRpilot: A Mixed-Reality System for Responsive Navigation of General Procedural Tasks},
  author={Yang, Hongliang and Zhou, Jin and Xu, Pengfei and Fu, Hongbo and Huang, Hui},
  booktitle={2025 IEEE International Symposium on Mixed and Augmented Reality (ISMAR)},
  pages={186--196},
  year={2025},
  organization={IEEE}
}

@article{liu2026semantic,
  title={Semantic Reality: Interactive Context-Aware Visualization of Inter-Object Relationships in Augmented Reality},
  author={Liu, Xiaoan and Gonzalez, Eric J and Numan, Nels and Cola{\c{c}}o, Andrea and Abramyan, Lucy and Zhu-Tian, Chen and Suzuki, Ryo and Gonzalez-Franco, Mar},
  journal={arXiv preprint arXiv:2604.05265},
  year={2026}
}

@inproceedings{carion2026sam,
  title={Sam 3: Segment anything with concepts},
  author={Carion, Nicolas and Gustafson, Laura and Hu, Yuan-Ting and Debnath, Shoubhik and Hu, Ronghang and Suris Coll-Vinent, Didac and Ryali, Chaitanya and Alwala, Kalyan Vasudev and Khedr, Haitham and Huang, Andrew and others},
  booktitle={International conference on learning representations},
  volume={2026},
  pages={138846--138923},
  year={2026}
}

@misc{meta_llama4_modelcard_2025,
  author       = {{AI@Meta}},
  title        = {{Llama 4 Model Card}},
  year         = {2025},
  howpublished = {\url{https://github.com/meta-llama/llama-models/blob/main/models/llama4/MODEL_CARD.md}},
  note         = {Accessed: 2026-05-25}
}

@article{singh2025openai,
  title={Openai gpt-5 system card},
  author={Singh, Aaditya and Fry, Adam and Perelman, Adam and Tart, Adam and Ganesh, Adi and El-Kishky, Ahmed and McLaughlin, Aidan and Low, Aiden and Ostrow, AJ and Ananthram, Akhila and others},
  journal={arXiv preprint arXiv:2601.03267},
  year={2025}
}

@misc{openaigpt512025,
  title   = {{GPT-5.1} Model},
  author  = {{OpenAI}},
  year    = {2025},
  howpublished     = {\url{https://developers.openai.com/api/docs/models/gpt-5.1}},
  note = {Accessed: 2026-05-25}
}

@bookchapter{Thomas2018,
    year=2018,
    pages={185-220},
    publisher={Springer},
    booktitle={Immersive Analytics (LNCS 11190)},
    title={Situated Analytics},
    author={Bruce Thomas and Gregory Welch and  Pierre Dragicevic and  Niklas Elmqvist and  Pourang Irani and  Yvonne Jansen and  Dieter Schmalstieg and  Aurelien Tabard and  Neven Elsayed and  Ross Smith and  Wesley Willett},
}

@article{rotondi20263d,
  title={3d scene graphs: Open challenges and future directions},
  author={Rotondi, Dennis and Argenziano, Francesco and Koch, Sebastian and Hughes, Nathan and B{\"u}chner, Martin and Wald, Johanna and Schmid, Lukas Rosenberger and Nardi, Daniele and Valada, Abhinav and Paull, Liam and others},
  journal={Annual Review of Control, Robotics, and Autonomous Systems},
  volume={10},
  year={2026},
  publisher={Annual Reviews}
}

@article{tekaev2026microservice,
  title={A Microservice Architecture for AI-Enhanced Augmented Reality Task Guidance in Dynamic Environments},
  author={Tekaev, Viacheslav and Carter, Payton and Williams, Luke and Amicis, Raffaele De},
  journal={SN Computer Science},
  volume={7},
  number={5},
  pages={386},
  year={2026},
  publisher={Springer}
}

@article{kolberg2026semantic,
  title={Semantic Scene Graphs for Creating a Localization-Ready Internet of Things},
  author={Kolberg, Jan and Pabst, Michael and Biener, Verena and Mori, Shohei and Schmalstieg, Dieter},
  journal={IEEE Transactions on Visualization and Computer Graphics},
  year={2026},
  publisher={IEEE}
}

@inproceedings{bickici2026think,
  title={Think While You Map: Asynchronous Vision-Language Agents for Incremental 3D Scene Graphs},
  author={Bickici, Deniz and Pabst, Michael and Mori, Shohei and Schmalstieg, Dieter},
  booktitle={European Conference on Computer Vision},
  pages={411--429},
  year={2026},
  organization={Springer}
}

@inproceedings{lee2025imaginatear,
  title={Imaginatear: Ai-assisted in-situ authoring in augmented reality},
  author={Lee, Jaewook and Aleotti, Filippo and Mazala, Diego and Garcia-Hernando, Guillermo and Vicente, Sara and Johnston, Oliver James and Kraus-Liang, Isabel and Powierza, Jakub and Shin, Donghoon and Froehlich, Jon E and others},
  booktitle={Proceedings of the 38th Annual ACM Symposium on User Interface Software and Technology},
  pages={1--21},
  year={2025}
}

@inproceedings{zhao2025guided,
  title={Guided reality: Generating visually-enriched ar task guidance with llms and vision models},
  author={Zhao, Ada Yi and Gunturu, Aditya and Do, Ellen Yi-Luen and Suzuki, Ryo},
  booktitle={Proceedings of the 38th Annual ACM Symposium on User Interface Software and Technology},
  pages={1--15},
  year={2025}
}

@inproceedings{lin2025samr,
  title={SAMR: A Spatial-Augmented Mixed Reality Method for Enhancing Vision-Language Models in 3D Scene Understanding},
  author={Lin, Junjian and Sun, Wenzhuo and Zhang, Xiangyu and Wang, Jianjian and Feng, Pingfa and Yu, Dingwen and Zhang, Jianfu},
  booktitle={2025 IEEE International Symposium on Mixed and Augmented Reality (ISMAR)},
  pages={857--866},
  year={2025},
  organization={IEEE}
}

@article{singh2026semanticxr,
  title={SemanticXR: Low Power, Real-time Queryable Semantic Mapping with a Device-Cloud Architecture},
  author={Singh, Rahul and Ray, Devdeep and Smith, Connor and Adve, Sarita},
  journal={IEEE Transactions on Visualization and Computer Graphics},
  year={2026},
  publisher={IEEE}
}

@article{elmqvist2011fluid,
  title={Fluid interaction for information visualization},
  author={Elmqvist, Niklas and Moere, Andrew Vande and Jetter, Hans-Christian and Cernea, Daniel and Reiterer, Harald and Jankun-Kelly, TJ},
  journal={Information Visualization},
  volume={10},
  number={4},
  pages={327--340},
  year={2011},
  publisher={SAGE Publications, Sage UK: London, England}
}

@inproceedings{liu2025reality,
  title={Reality proxy: fluid interactions with real-world objects in mr via abstract representations},
  author={Liu, Xiaoan and Jia, Difan and Liu, Xianhao Carton and Gonzalez-Franco, Mar and Zhu-Tian, Chen},
  booktitle={Proceedings of the 38th Annual ACM Symposium on User Interface Software and Technology},
  pages={1--16},
  year={2025}
}

@article{kolberg2026vibecodingrealityrapid,
  title={Vibe Coding Reality: Rapid Prototyping of Spatially Aware Augmented Reality Applications},
  author={Kolberg, Jan and Pabst, Michael and Mori, Shohei and Schmalstieg, Dieter},
  journal={arXiv preprint arXiv:2611.37505},
  year={2026}
}

\end{document}